\documentclass[reprint,onecolumn,amsmath,amssymb,aps,nofootinbib,nobibnotes,pre]{revtex4-2}

\usepackage{graphicx} 
\usepackage[colorlinks=true,linkcolor=blue,citecolor=blue,urlcolor=blue]{hyperref}
\usepackage{bm}
\usepackage{placeins}

\allowdisplaybreaks

\begin{document}

\title{Geometric Propulsion of a Quantum-Controlled Scallop}
\author{Hisao Hayakawa}
\email{hisao@yukawa.kyoto-u.ac.jp}
\affiliation{Center for Gravitational Physics and Quantum Information, Yukawa Institute for Theoretical Physics, Kyoto University, Kitashirakawa-Oiwakecho, Sakyo-ku, Kyoto 606-8502, Japan}
\date{\today}

\begin{abstract}
We study geometric translation of a one-coordinate scallop whose
shape and environmental resistance are controlled by an Andreev bound
state (ABS). In a Zwanzig bath with fixed axial coupling coefficients,
the full force-free connection is an exact differential: retaining the
occupation-derivative term cancels the cycle displacement. For an
alternative two-site bath with independent cosine--sine oscillator
pairs, we eliminate the oscillators while keeping the ABS occupation
operator. In the weak-modulation, quasistatic limit, subsequent ABS
averaging gives the same axial force as projection onto the instantaneous
Gibbs occupation before bath elimination. There is no separate axial
force proportional to the control velocities at this order. With weak
electromechanical backaction, the resulting curvature is proportional
to the Jacobian of the ABS pairing and occupation responses. A finite
control loop displays an intermediate-temperature maximum. 
At second order in modulation, occupation correlations modify the local resistance, but their cycle contribution vanishes for the gate-centered loop by reflection symmetry. 
At a tuned resistance ratio, the displacement difference between two reflected loops isolates the occupation-spectrum contribution and changes sign as the bath bandwidth is varied in the narrow-line limit.
%Mirrored off-axis loops isolate the occupation-spectrum contribution at a tuned resistance ratio, with a sign reversal as the bath bandwidth is varied. 
The calculation applies to slow classical mechanical trajectories coupled to a fast quantum internal state.
\end{abstract}
\maketitle

% REVTeX displays subsection entries independently of tocdepth.
\begingroup
\makeatletter
\let\l@subsection\@gobbletwo
\makeatother
%\tableofcontents
\endgroup

%%%%%%%%%%%%%%%%%%%%
\section{Introduction}
\label{sec:introduction}
%%%%%%%%%%%%%%%%%

At low Reynolds number, the instantaneous Stokes resistance relates
swimmer velocities to forces \cite{HappelBrenner,KimKarrila,Lauga2009}.
For a force-free swimmer with one shape coordinate and fixed
hydrodynamic conditions, opening and closing retrace the same axial
displacement. This is the content of Purcell's scallop theorem
\cite{Purcell1977}. The geometric description of swimming expresses the
displacement as the integral of a kinematic one-form. Independent shape
coordinates can give that one-form a nonzero curvature, as in the
three-sphere swimmer \cite{Shapere1989,Ishimoto2012,Najafi2004,Golestanian2008}.
The resistance of a hinge can itself depend on its opening angle
\cite{Moffatt1964,Kim1986}. Shape dependence alone still yields an exact
axial displacement differential.

In the previous paper \cite{Hayakawa2026}, we extended this argument to a
classical stochastic scallop. If the force-free connection is $G(x)$,
the mean displacement per cycle vanishes in the periodic state at any
driving rate, even when two controls steer the shape distribution.
An independently tunable hydrodynamic response $G(x,\bm\theta)$ can give
a nonzero cycle displacement. For a factorized connection, the earlier
work expressed this displacement as a loop integral involving a shape
moment and the hydrodynamic modulation, and obtained a curvature flux
in the slow limit. A reflecting harmonic model and a hinged-bead model
with variable slip illustrated the thermal and hydrodynamic aspects of
that result \cite{Hayakawa2026}. Here we ask how an internal quantum
state can supply the independent resistance modulation.

Closed control cycles also appear in stochastic pumps
\cite{Astumian2002,parrondo,sinitsyn1,sinitsyn2,sagawa} and in adiabatic
quantum transport
\cite{berry,xiao,thouless1,thouless2,brouwer,s-th-ch1,s-th-ch2,s-th-ch3,s-th-spin1,qme1,yuge1}.
Experimental examples include charge pumps \cite{ex-ch1,ex-ch2,ex-ch2.5,ex-ch3,ex-ch5},
a spin pump \cite{ex-spin1}, and Thouless pumps in optical lattices
\cite{ex-thou1,ex-thou2}. Here the integrated quantity is the axial
displacement fixed by the mechanical force balance. Its one-form comes
from the environmental resistance and the quasistatic deformation response.
Avron, Gutkin, and Oaknin derived a geometric swimming law for a
scatterer in an ideal quantum gas and obtained quantized strokes in a
one-dimensional Fermi gas at zero temperature \cite{AvronQuantum}.
Here the quantum degree of freedom resides inside the swimmer. The
two site drags convert its equilibrium response into a mechanical
displacement whose scale is continuously tunable. The classical
two-sphere pushmepullyou changes sphere radii and separation
\cite{Pushmepullyou}. A thermal two-sphere swimmer can instead combine
extension-dependent drag with a temperature difference \cite{Li2025}.
Our control cycle changes the deformation and drag ratio at one
temperature.

A state-dependent cross resistance by itself leaves the axial balance
incomplete. When a shifted oscillator couples through a fixed axial
coefficient, the axial force contains the time derivative of the entire
shift. The occupation-rate term then cancels the cycle displacement
suggested by the cross resistance alone. We construct a second bath with
two independent site channels, each consisting of matched cosine--sine
oscillator pairs. Site motion changes the direction of a coupling
vector, while the internal occupation changes its magnitude. This
structure produces an occupation-dependent axial resistance and suppresses
the separate occupation-rate force at the order that determines quasistatic
propulsion. In a proximitized quantum dot, the pairing expectation drives
the shape and the occupation modulates the bath. Both expectations vary
with the dot level and the induced pairing amplitude.

Externally driven translation also offers a comparison with activity
generated by engineered dissipation, monitoring, or heat conversion
\cite{Adachi2022,Takasan2024,Gipouloux2026,Antonov2025,Penner2025,Steiner2026}.
For our cycle, the prescribed pairing and occupation responses suffice
to compute the leading displacement. The first sensitivity to the
connected occupation spectrum enters at second order in the
resistance modulation.

Section~\ref{sec:geometry} sets up the force-free connection.
Section~\ref{sec:bath_models} derives the fixed-coefficient cancellation
and the two-site force law. Section~\ref{sec:quantum_control} introduces
the Andreev bound-state (ABS) model and gives the analytic curvature.
Section~\ref{sec:numerical_demo} evaluates the displacement over finite
control loops, and Sec.~\ref{sec:discussion} discusses the implications
and regime of validity. Appendix~\ref{sec:QGLE} gives the multicomponent
quantum Langevin derivation. Appendix~\ref{app:operator_elimination} retains
the occupation operator while eliminating the two-site bath and calculates
the second-order resistance. Appendix~\ref{sec:explicit_abs} derives the
ABS responses and the curvature used in the figures.
Appendix~\ref{app:finite_normal} discusses the effects of finite occupation linewidth from an equilibrium normal lead.

%%%%%%%%%%%%%%%%%%%%%%%%%%%%%%
\section{Force-free mechanical connection}
\label{sec:geometry}
%%%%%%%%%%%%%%%%%%%%%%%%%%%%

Let $X$ be the axial position, $x$ the single mechanical deformation
coordinate, and $\bm\theta=(\theta_1,\theta_2)$ the external controls.
Appendix~\ref{sec:QGLE} develops the microscopic oscillator-bath
elimination. Here we use the overdamped mean force on slow classical
mechanical trajectories. The protocol time is long compared with the
bath memory and the shape and internal-state relaxation times. The
swimmer is unloaded and the shape follows a stable stationary branch
$x=x_{\rm ss}(\bm\theta)$.

Write the local axial balance and the corresponding displacement as
\begin{align}
0&=-\zeta_{XX}\dot X-\zeta_{Xx}\dot x-\sum_i L_i\dot\theta_i,\nonumber\\
dX&=-G\,dx-\sum_i (L_i/\zeta_{XX})\,d\theta_i,
\qquad G=\zeta_{Xx}/\zeta_{XX}.
\label{eq:G_general}
\end{align}
Here $\zeta_{XX}>0$ is the translational resistance, $\zeta_{Xx}$
the cross resistance, and $L_i$ the coefficient of a direct force
$-L_i\dot\theta_i$ at fixed mechanical coordinates. An occupation-rate
force contributes through both the shape and explicit control
derivatives of the occupation.

When $L_i=0$, set $B_i=\partial_{\theta_i} x_{\rm ss}$. The control-space
mechanical connection and curvature become
\begin{align}
{\cal A}^{\rm mech}_i&=-G(x_{\rm ss},\bm\theta)B_i,\nonumber\\
{\cal F}^{\rm mech}_{12}
&=\partial_{\theta_1}{\cal A}^{\rm mech}_2-
  \partial_{\theta_2}{\cal A}^{\rm mech}_1
=(\partial_{\theta_2}G)_x B_1-(\partial_{\theta_1}G)_x B_2 .
\label{eq:F_simplified_core}
\end{align}
Mixed derivatives of $x_{\rm ss}$ commute, and the two terms
proportional to $(\partial_xG)B_1B_2$ cancel. The explicit derivatives
of $G$ are taken at fixed $x$ before evaluation on the stationary branch.
For an oriented closed loop $\mathcal C=\partial\Sigma$,
\begin{equation}
\Delta X=\oint_{\cal C}\sum_i{\cal A}^{\rm mech}_i\,d\theta_i
        =\iint_\Sigma {\cal F}^{\rm mech}_{12}\,d\theta_1\,d\theta_2 .
\label{eq:deltaX_core}
\end{equation}
If $G=G(x)$, then $-G(x)dx$ is exact and the cycle integral vanishes.
The curvature also vanishes if $G(x_{\rm ss},\bm\theta)$ and
$x_{\rm ss}$ both depend on the controls through one scalar response.

%%%%%%%%%%%%%%%%%%%%
\section{Fixed-coefficient and two-site oscillator baths}
\label{sec:bath_models}
%%%%%%%%%%%
\subsection{Fixed translational coefficients}
\label{subsec:state_dependent_zwanzig}
%%%%%%%%%%%%%%%%%%%%%%%%%%

Consider independent bath families labelled by $a$. For each oscillator $(k,a)$ we write
\begin{equation}
\hat H_{\rm bath}^{(a)}
=\sum_k\left[
\frac{\hat p_{ka}^2}{2m_{ka}}
+\frac{m_{ka}\omega_{ka}^2}{2}
\left(
\hat q_{ka}-\frac{\hat\Phi_{ka}}{m_{ka}\omega_{ka}^2}
\right)^2
\right],
\label{eq:generalized_zwanzig_bath}
\end{equation}
where the collective system operator seen by the bath is chosen as
\begin{equation}
\hat\Phi_{ka}
=c_{ka,X}\hat X+
\left(c^{(0)}_{ka,x}+c^{(n)}_{ka,x}\hat n\right)\hat x .
\label{eq:Phi_state_dependent}
\end{equation}
Because $\hat X$ and $\hat x$ commute with the internal occupation operator $\hat n$, no ordering ambiguity occurs in Eq.~\eqref{eq:Phi_state_dependent}. The occupation varies under the internal dynamics and the protocol. The derivative of the full shift therefore contains $\dot{\hat n}$, including after projection onto a slowly varying mean occupation.
See Appendix \ref{sec:QGLE} for the microscopic derivation.

The bath equation remains linear,
\begin{equation}
\ddot{\hat q}_{ka}+\omega_{ka}^2\hat q_{ka}
=\frac{1}{m_{ka}}\hat\Phi_{ka}(t),
\label{eq:bath_eq_generalized}
\end{equation}
so that the harmonic bath can still be eliminated exactly. The dissipative part of the force on $X$ contains the retarded derivative of $\hat\Phi_{ka}$. In the local Ohmic limit the axial dissipative force is
\begin{equation}
\hat F_X^{\rm diss}
=-\zeta_{XX}\dot{\hat X}
-\zeta_{Xx}(\hat n)\dot{\hat x}
-\Lambda_{Xn}(\hat x)\dot{\hat n},
\label{eq:FX_generalized}
\end{equation}
with
\begin{align}
\zeta_{XX}
&=\sum_{ka}\eta_{ka}c_{ka,X}^2,
\label{eq:zetaXX_generalized}\\
\zeta_{Xx}(\hat n)
&=\sum_{ka}\eta_{ka}c_{ka,X}
\left(c^{(0)}_{ka,x}+c^{(n)}_{ka,x}\hat n\right),
\label{eq:zetaXx_generalized}\\
\Lambda_{Xn}(\hat x)
&=\hat x\sum_{ka}\eta_{ka}c_{ka,X}c^{(n)}_{ka,x}.
\label{eq:LambdaXn_generalized}
\end{align}
Here $\eta_{ka}$ denotes a nonnegative weight in a channel decomposition of the continuum low-frequency resistance. The $x$ equation contains the corresponding reciprocal terms. At fixed value of the internal observable, the dissipative tensor has a Gram-matrix structure,
\begin{equation}
\zeta_{ij}(n)
=\sum_{ka}\eta_{ka}v_{ka,i}(n)v_{ka,j}(n),
\qquad
\bm v_{ka}(n)=
\begin{pmatrix}
c_{ka,X}\\
c^{(0)}_{ka,x}+c^{(n)}_{ka,x}n
\end{pmatrix},
\label{eq:gram_resistance}
\end{equation}
and is therefore positive semidefinite. A strictly positive-definite resistance is obtained by including at least two non-collinear bath vectors or an additional independent mechanical dissipation channel. Ref.~\cite{Hayakawa2026} used a positive-definite resistance at the hydrodynamic level.

Let $A_X=\sum_{ka}\eta_{ka}c_{ka,X}^2>0$,
$B=\sum_{ka}\eta_{ka}c_{ka,X}c^{(0)}_{ka,x}$, and
$C=\sum_{ka}\eta_{ka}c_{ka,X}c^{(n)}_{ka,x}$.
Here $B$ is a bath coefficient. The pairing operator is denoted by $\hat B$. In the adiabatic projected description, with
$n=\operatorname{Tr}(\hat n\hat\rho_{\rm ss})$, the full force-free
connection is
\begin{equation}
dX=-\frac{B+Cn}{A_X}\,dx-\frac{Cx}{A_X}\,dn
   =-\frac{1}{A_X}\,d\big[(B+Cn)x\big].
\label{eq:generalized_connection_xn}
\end{equation}
This is an exact differential on $(x,n)$ and remains so after substituting
$x=x_{\rm ss}(\bm\theta)$ and $n=n_{\rm ss}(x_{\rm ss},\bm\theta)$.
The two mixed contributions cancel: their curvatures are $+(C/A_X)dx\wedge dn$
and $-(C/A_X)dx\wedge dn$. Both terms are linear in $C$ and in the protocol rate. The full curvature and cycle
displacement vanish at every temperature for which the internal cycle
closes, independently of electromechanical backaction.

There is also a periodic-mean version of the result for a retarded bath.
For each oscillator the axial friction is proportional to $c_{ka,X}$
times a time-translation-invariant convolution of the derivative of
Eq.~\eqref{eq:Phi_state_dependent}. Suppose transients have decayed,
$\langle x\rangle$ and $\langle nx\rangle$ are periodic,
the mean force from noise and the external load have zero period average,
and the total axial DC drag is finite and positive. The period average
of each convolution is its DC weight times the average derivative.
Only the mean axial drift can remain. The period-averaged axial force
balance (with zero mean acceleration if inertia is kept) then sets
that drift to zero. 
Appendix~\ref{app:fixed_memory} gives the operator equation, in which
the joint expectation $\langle\hat n\hat x\rangle$ enters directly.

%%%%%%%%%%%%%%%
\subsection{Two-site bath with occupation-dependent resistance}
\label{subsec:two_site_bath}
%%%%%%%%%%%%%%%

Consider an alternative environment with two independent site channels
$a=1,2$, whose positions are $s_a=X+u_a(x)$. Each channel contains matched
cosine and sine oscillators with identical masses, frequencies, and
spectral weights within each pair. In the projected model use the two
components of the system shift
\begin{equation}
\bm\Phi_{ka}
=c_{ka}\Lambda_a(n)
    \bm e(\kappa s_a),\qquad
\bm e(\phi)=(\cos\phi,\sin\phi),
\label{eq:site_shift}
\end{equation}
in the two shifted squares of Eq.~\eqref{eq:generalized_zwanzig_bath}.
Here $c_{ka}$ are constant coupling scales, $\kappa>0$ is a wavenumber,
and $\Lambda_a$ is a dimensionless amplitude. Translation rotates
each degenerate oscillator pair without changing its quadratic energy.
We first display the local force obtained by setting $n$ to its
instantaneous Gibbs mean. We then show that this leading force is
unchanged if the oscillators are eliminated with $\hat n$ retained.

For the projected shifts, the local Ohmic contribution from a pair to
the force along $X$ is $-\eta_{ka}(\partial_X\bm\Phi_{ka})\cdot
\dot{\bm\Phi}_{ka}$. With $\bm e_\perp=\partial_\phi\bm e$,
\begin{align}
\partial_X\bm\Phi_{ka}&=c_{ka}\kappa\Lambda_a\bm e_\perp,\\
\dot{\bm\Phi}_{ka}&=c_{ka}\left[
\kappa\Lambda_a \bm e_\perp(\dot X+u_a'\dot x)
+\Lambda_a'\bm e\,\dot n\right].
\end{align}
The dot product $\bm e_\perp\cdot\bm e$ vanishes at equal times.
Orthogonality eliminates the term proportional to $\dot n$ and gives
\begin{align}
F_X^{\rm diss}
 &=-\sum_a\gamma_a(n)(\dot X+u_a'\dot x),
\qquad
\gamma_a(n)=\kappa^2\Lambda_a^2(n)\sum_k\eta_{ka}c_{ka}^2 .
\label{eq:site_force}
\end{align}
The mechanical resistance is $\sum_a\gamma_a(1,u_a')^{\mathsf T}(1,u_a')$,
with determinant $\gamma_1\gamma_2(u'_2-u'_1)^2$. It is
positive definite for positive site weights and distinct site derivatives.
An amplitude change can still dissipate energy in the radial direction.
The tangential and radial derivatives are orthogonal at equal times.

For concreteness, let $u_1=0$, $u_2=\ell x$ with $\ell\ne0$, and
$\Lambda_1=\Lambda_{10}$, $\Lambda_2=\Lambda_{20}(1+\nu n)$,
where $\nu$ is a small dimensionless modulation. Here $x$, $X$, and
$s_a$ have units of length and $\ell$ is dimensionless. This choice
takes $X=s_1$ as the reference position. A center-of-mass convention
$X'=X+c x$ changes $G$ to $G-c$ and gives the same cycle displacement
whenever $x$ returns to its initial value. An additive constant in
$s_2-s_1$ fixes the reference site separation and can be absorbed in
the phase origin of the independent oscillator pair. Let $\gamma_{10}$ and
$\gamma_{20}$ be the site resistances at $\nu=0$. The force-free rule
is $dX=-G(n)\,dx$ with
\begin{align}
G(n)
 &=\frac{\ell\gamma_{20}(1+\nu n)^2}
 {\gamma_{10}+\gamma_{20}(1+\nu n)^2}
 =G_0+g_n n+O(\nu^2),\nonumber\\
G_0&=\frac{\ell\gamma_{20}}{\gamma_{10}+\gamma_{20}},\nonumber\\
g_n&=\frac{2\nu\ell\gamma_{10}\gamma_{20}}{(\gamma_{10}+\gamma_{20})^2}.
\label{eq:G_n_minimal}
\end{align}
In the scalar projected model the curvature two-form is
$G'(n)\,dx\wedge dn$. This vanishes at zero modulation or with
identical site shape derivatives. The translational derivatives of the two-site shifts rotate with
the site positions and vary in magnitude with the occupation.

%%%%%%%%%%%%%%%
\subsection{Axial force with the oscillator bath eliminated first}
\label{subsec:operator_main}
%%%%%%%%%%%%%%%

Keeping $\hat\Lambda_2=\Lambda_{20}(1+\nu\hat n)$, we eliminate the
oscillators first and only then take the ABS expectation. 
The operator history force is derived in Appendix~\ref{app:first_order}.
The contribution involving $\dot{\hat n}$ is multiplied by the
sine of the change of site phase across the bath memory. For a
smooth protocol driven at rate $\Omega$, this contribution to the
mean axial force is $O(\nu\Omega^2)$ when the bath memory has a
finite first moment; it cannot cancel the $O(\nu\Omega)$
geometric force. Through first order in $\nu$ and to leading
order in the protocol rate, the force from the two sites is
\begin{equation}
 \langle F_X\rangle
 =-\gamma_{10}\dot X
 -\gamma_{20}\bigl(1+2\nu n_{\rm ss}\bigr)(\dot X+\ell\dot x).
\label{eq:operator_main_force}
\end{equation}
Here $n_{\rm ss}$ is the unmodulated instantaneous Gibbs occupation
at fixed $(x,\bm\theta)$. We evaluate the mean force on prescribed
slow classical site trajectories, with a separate fast ABS
thermalizer, and then use it in the quasistatic mechanical balance.
Equation~\eqref{eq:operator_main_force} reproduces
Eq.~\eqref{eq:G_n_minimal} through first order in $\nu$.
The elimination requires $\Omega\tau_{\rm ABS}$,
$\Omega\tau_x$, and $\Omega\tau_{\rm bath}$ to be small, where
$\tau_x$ is the mechanical shape relaxation time and $\tau_{\rm bath}$
denotes a characteristic memory time. For a finite stroke, the site
phase also changes little over a memory time,
$\kappa\max|\dot s_a|\tau_{\rm bath}\ll1$.
The continuum limit defining finite DC drag precedes $\Omega\to0$.
This force yields the leading cycle displacement in
Fig.~\ref{fig:deltaX_temperature}(a) with the occupation retained
as an operator during oscillator elimination.
Section~\ref{app:second_order} gives the first
occupation-correlation correction.

%%%%%%%%%%%%%%%%%%%%%%%%%%%%%%%%
\section{Andreev bound states and propulsion curvature}
\label{sec:quantum_control}
%%%%%%%%%%%%%%%%%%%%%%%%

We use the effective Hamiltonian of a noninteracting proximitized
single-level dot in the large-gap limit
\cite{Meng2009,MartinRodero2011,Ma2019}. 
The controls are $\bm\theta=(\epsilon_0,\Delta_d)$, with dot level $\epsilon_0$
measured from the reservoir chemical potential and induced pairing
amplitude $\Delta_d$. The superconducting phase $\phi$, the
reservoir chemical potential, and the temperature $T$ are held fixed
during a cycle. With $d_\sigma$ the dot annihilation operator for
spin $\sigma$, the fixed-shape Hamiltonian is
\begin{align}
\hat H_{\rm in}(x;\bm\theta)&=\epsilon_0\hat n-\Delta_x\hat B,\qquad
\Delta_x=\Delta_d+\lambda_x f(x),\nonumber\\
\hat n&=\sum_\sigma d_\sigma^\dagger d_\sigma,\nonumber\\
\hat B&=e^{i\phi}d_\uparrow^\dagger d_\downarrow^\dagger+
        e^{-i\phi}d_\downarrow d_\uparrow .
\label{eq:H_in_compact}
\end{align}
Here $\lambda_x$ is an electromechanical coupling energy and $f(x)$
is dimensionless. A separate fast thermalizer is assumed to enforce
detailed balance and equilibrate both ABS parities. The unmodulated
dot therefore has the Gibbs state at inverse temperature
$\beta=(k_{\rm B}T)^{-1}$. Appendix~\ref{sec:explicit_abs} derives the
pairing and occupation expectations,
\begin{equation}
b=\frac{\Delta_x}{R_x}\tanh\!\left(\frac{\beta R_x}{2}\right),
\qquad
n_{\rm ss}=1-\frac{\epsilon_0}{R_x}\tanh\!\left(\frac{\beta R_x}{2}\right),
\qquad R_x=\sqrt{\epsilon_0^2+\Delta_x^2}.
\label{eq:b_n_main}
\end{equation}
The anomalous expectation $b$ reflects the mixing of the empty and
doubly occupied dot states in the even-parity eigenstates.

With mechanical potential $U_{\rm m}(x)$, the dot exerts
$F_{x,\rm ss}^{\rm q}=-\langle\partial_x\hat H_{\rm in}\rangle
=\lambda_x f'(x)b$. The stationary force balance and implicit
susceptibility on the stable branch are
\begin{align}
U_{\rm m}'(x_{\rm ss})&=F_{x,\rm ss}^{\rm q}(x_{\rm ss};\bm\theta),\\
B_i&=\frac{(\partial_{\theta_i}F_{x,\rm ss}^{\rm q})_x}
{U_{\rm m}''(x_{\rm ss})-\partial_x F_{x,\rm ss}^{\rm q}}
\bigg|_{x=x_{\rm ss}}.
\label{eq:B_corrected}
\end{align}
The denominator is the positive effective shape stiffness. In the
benchmark we take $U_{\rm m}=kx^2/2$ with $k>0$ and $f=x/\ell_x$ with
$\ell_x$ a characteristic length. We neglect the shift
$\lambda_x x/\ell_x$ in the Gibbs responses to leading order in
electromechanical backaction. Thus
\begin{equation}
x_{\rm ss}=-a b,\qquad a=-\frac{\lambda_x}{k\ell_x}.
\label{eq:xss_b_minimal}
\end{equation}
The signed $a$ has units of length. Put
$E_{\rm fb}=\lambda_x^2/(k\ell_x^2)$. Before expanding in backaction
the two exact stationary relations in this harmonic model are
$x_{\rm ss}=-a b(\epsilon_0,\Delta_x)$ and
$\Delta_x=\Delta_d+E_{\rm fb}b(\epsilon_0,\Delta_x)$.
The stiffness ratio is $k_{\rm eff}/k=1-E_{\rm fb}\partial_{\Delta_x}b$.
For the gapped loops below, $E_{\rm fb}\ll\min_{\cal C}R$ and
$E_{\rm fb}\max_{\cal C}|\partial_{\Delta_x} b|\ll1$ suffice for the
weak-backaction expansion. In the formulas
below, $b$ and $n=n_{\rm ss}$ are evaluated at $\Delta_x=\Delta_d$.
The benchmark therefore has $R=\sqrt{\epsilon_0^2+\Delta_d^2}$ and
$h(R)=\tanh(\beta R/2)$.

Using $G=G_0+g_n n$ from Eq.~\eqref{eq:G_n_minimal}, the oriented
curvature of the two-site bath is
\begin{align}
{\cal F}^{\rm mech}_{\epsilon_0\Delta_d}
&=-ag_n\big[(\partial_{\Delta_d}n)(\partial_{\epsilon_0}b)
            -(\partial_{\epsilon_0}n)(\partial_{\Delta_d}b)\big]
\nonumber\\
&=-ag_n\,\frac{\beta}{2R}\,
\tanh\!\left(\frac{\beta R}{2}\right)
\operatorname{sech}^2\!\left(\frac{\beta R}{2}\right).
\label{eq:F_analytic_minimal}
\end{align}
The bracket is the Jacobian of $(b,n)$ with respect to
$(\epsilon_0,\Delta_d)$ in the order shown. Its magnitude measures
the independence of the two ABS response directions. At high
temperature the normalized curvature tends to $\beta^2/4$ to
leading order. At low temperature and fixed $R>0$ it is
asymptotic to $(2\beta/R)e^{-\beta R}$. These limits give a
finite-temperature maximum of the magnitude of the flux for a loop
whose interior stays away from $R=0$. Appendix~\ref{sec:explicit_abs}
gives the Jacobian calculation and the small-loop expansion.

%%%%%%%%%%%%%%%%%%%%%%
\section{Numerical demonstration}
\label{sec:numerical_demo}
%%%%%%%%%%%%%%%%%%%%%%%%

Take $D=\bar\Delta_d>0$, set $D=k_{\rm B}=1$ in the numerical
calculation, and use the counterclockwise circle
\begin{equation}
(\epsilon_0,\Delta_d)=(A\cos\varphi,D+A\sin\varphi),
\qquad 0\leq\varphi<2\pi .
\label{eq:numerical_loop}
\end{equation}
We report $\Delta X/(-ag_n)$ for the two-site bath to first order in $\nu$,
using Eq.~\eqref{eq:operator_main_force}. The factor $-ag_n$ sets the
physical displacement scale.
The surface quadrature and the independent boundary quadrature
are detailed in Appendix~\ref{sec:explicit_abs}. The local-area estimate
uses the leading term of Eq.~\eqref{eq:small_area_new}.

%%%%%%%%%%%%%%%%%%%%
\begin{figure}[htbp]
\centering
\includegraphics[width=.70\linewidth]{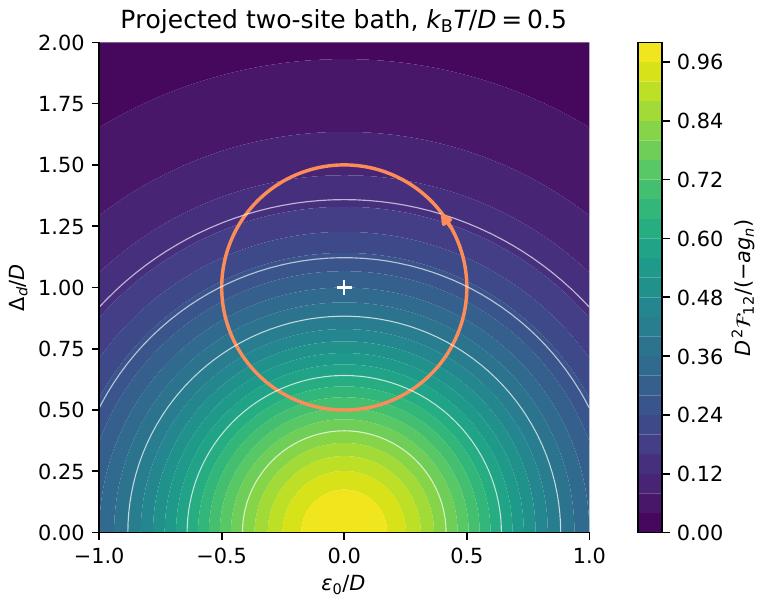}
\caption{Rescaled curvature of the two-site bath to first order in $\nu$ at
$k_{\rm B}T/D=0.5$, with a counterclockwise loop of radius $A/D=0.5$ centered
at $(\epsilon_0/D,\Delta_d/D)=(0,1)$. The fixed-coefficient bath has
identically zero curvature on the entire plane.}
\label{fig:curvature_loop}
\end{figure}
%%%%%%%%%%%%%%%%%%

Figure~\ref{fig:curvature_loop} shows the curvature landscape. For $A<D$
the disk stays away from $R=0$, so the full disk integral tends to
zero exponentially in the cold limit and as $T^{-2}$ in the hot limit of the effective dot model. The large-gap
realization also requires the reservoir gap to exceed the relevant
dot and thermal energies.
For $A/D=0.5$, the finite-loop displacement magnitude peaks at
$k_{\rm B}T/D=0.445257$, with $\Delta X/(-ag_n)=0.260402$.
The local-area result has its maximum at $k_{\rm B}T/D=0.495267$.
The finite disk samples a range of $R$ and shifts the maximum downward.
The actual sign of the displacement also depends on $ag_n$ and reverses
when the loop is traversed backwards.

%%%%%%%%%%%%%%%%%%%%
\begin{figure}[htbp]
\centering
\includegraphics[width=\linewidth]{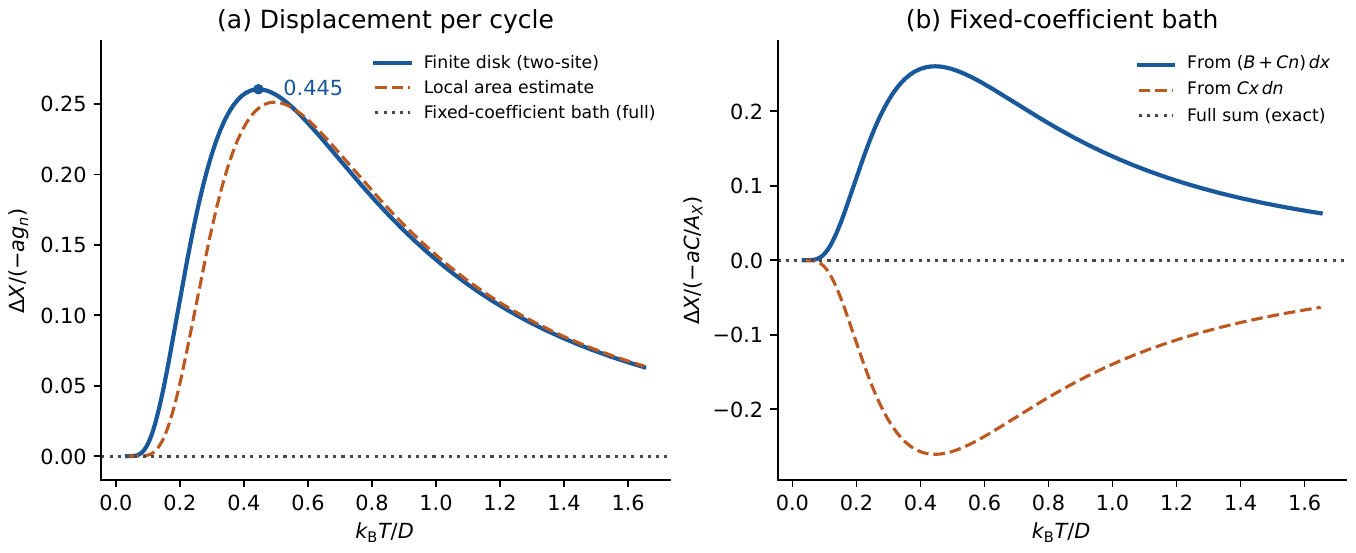}
\caption{Two calculations for the same loop ($A/D=0.5$) and ABS
responses. (a) Quasistatic two-site displacement at leading order
in $\nu$, with the force from Eq.~\eqref{eq:operator_main_force}:
finite-disk quadrature and the local area estimate. The full
fixed-coefficient bath is zero.
(b) Fixed-coefficient bath alone, with its own normalization $-aC/A_X$
for $C\ne 0$. The individual $dx$ and $dn$ contributions are nonzero
and opposite. Their exact sum is the dotted zero line.}
\label{fig:deltaX_temperature}
\end{figure}
%%%%%%%%%%%%%%%%%%

Figure~\ref{fig:deltaX_temperature}(b) resolves the two terms in
Eq.~\eqref{eq:generalized_connection_xn}. With $x=-ab$ the
normalized contributions are $-\oint n\,db$ and $-\oint b\,dn$.
Their sum is $-\oint d(nb)=0$. The $dx$ term and the two-site
result have the same normalized curve. In the fixed-coefficient
bath the $dn$ term cancels it.

%%%%%%%%%%%%%%%
\begin{figure}[htbp]
\centering
\includegraphics[width=\linewidth]{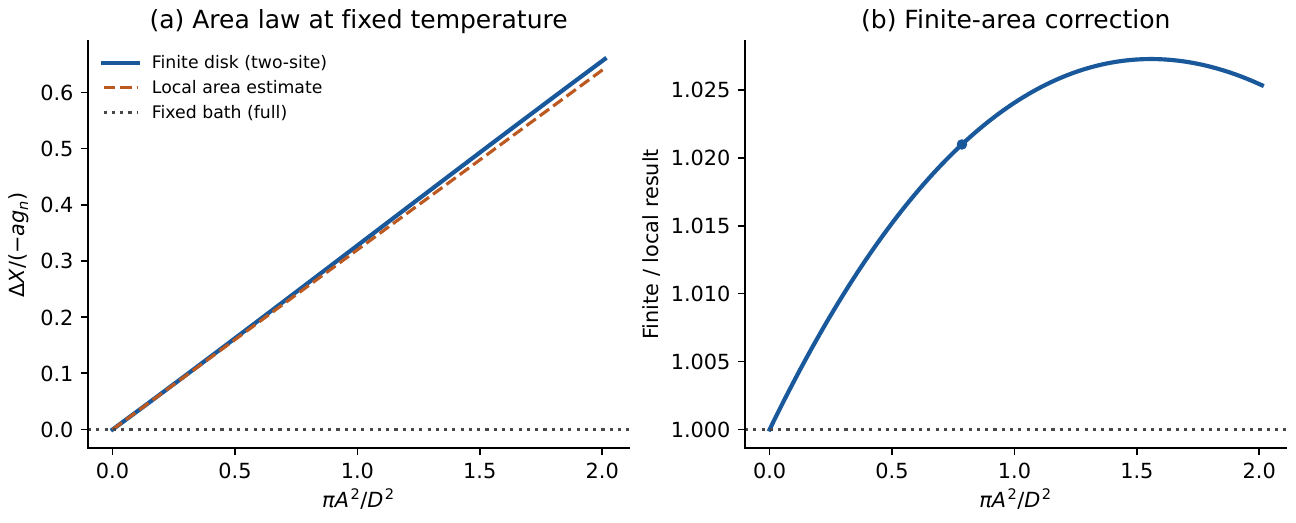}
\caption{Area scaling at $k_{\rm B}T/D=0.5$. (a) Finite-disk two-site
result versus its local-area estimate and the exact fixed-bath null.
(b) The ratio of the finite-disk result to the local-area estimate approaches unity
as $A\to0$. The marker indicates $A/D=0.5$.}
\label{fig:area_scaling}
\end{figure}
%%%%%%%%%%%%%%%%%

Figure~\ref{fig:area_scaling} verifies the small-loop slope
$D^2\mathcal F_{12}(0,D)/(-ag_n)=0.319850$ at $k_{\rm B}T/D=0.5$.
At $A/D=0.5$ the finite-disk result exceeds the local-area estimate
by $2.10\%$. The first correction is proportional to $A^4$ for these centered circles.

To express the peak in units of length, set
$r=\gamma_{20}/(\gamma_{10}+\gamma_{20})$. At the peak,
$|\Delta X_{[1]}|=0.52080\,|a\ell\nu|r(1-r)$, at most
$0.13020\,|a\ell\nu|$ for the baseline drags of this benchmark.
Here $[1]$ denotes the term linear in $\nu$. Solving the implicit
shape equation at the same $A/D$ tests the weak-backaction result.
For $E_{\rm fb}/D=0.05$ and $0.10$ the peak temperatures become
$k_{\rm B}T/D=0.47137$ and $0.49777$, with normalized peak
displacements $0.24776$ and $0.23610$, respectively. These values
use $-\oint n\,db$ at the self-consistent $\Delta_x$; the minimum
$k_{\rm eff}/k$ along the corresponding peak-temperature loops is
$0.96054$ and $0.92492$. The normalization removes the explicit
dependence of $a$ on the electromechanical coupling.

%%%%%%%%%%%%%%%
\subsection{Parity preparation and a pair of reflected loops}
%%%%%%%%%%%%

\begin{figure}[htbp]
\centering
\includegraphics[width=.94\linewidth]{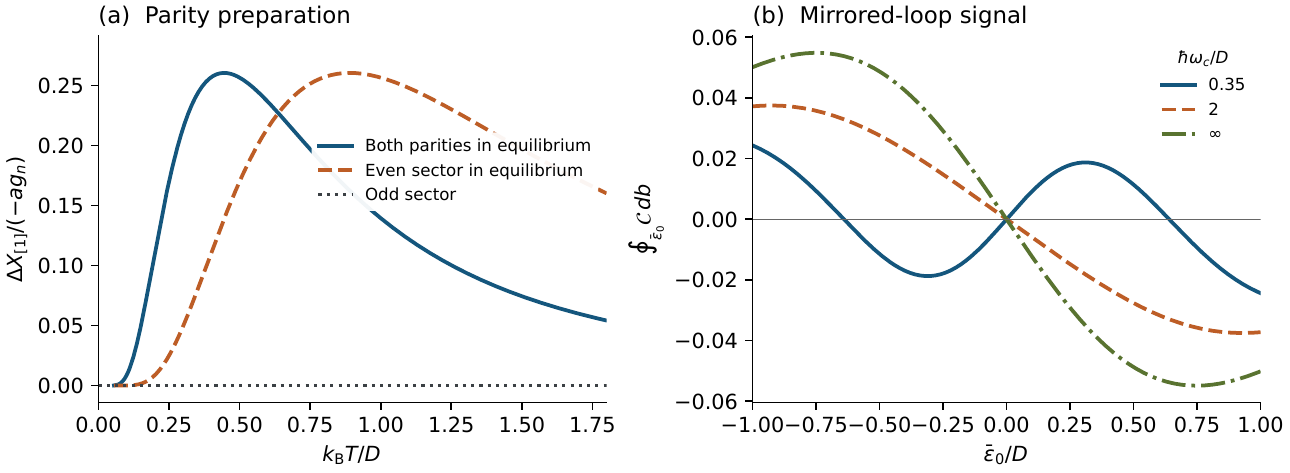}
\caption{Two tests of the internal-state model for $A/D=0.5$ in
the weak-backaction limit. (a) First-order displacement for the
gate-centered circle with each indicated parity preparation.
(b) Coefficient of the second-order displacement half-difference,
Eq.~\eqref{eq:mirror_signal}, for the both-parity ensemble at
$k_{\rm B}T/D=0.5$ and $r=1/4$. The narrow-line formula
\eqref{eq:app_C_ABS} uses $f(\omega)=1/[1+(\omega/\omega_c)^2]$.
At $\epsilon_c/D=0.5$ the coefficients are $0.01143$, $-0.02763$,
and $-0.04872$ in order of increasing cutoff. The last curve is the
broadband limit. Both loops are traversed counterclockwise.}
\label{fig:parity_mirror}
\end{figure}

If parity is conserved during a stroke but the even levels equilibrate
with each other, the even-sector partition function is
$Z_{\rm e}=2e^{-\beta\epsilon_0}\cosh(\beta R)$. Thus the function
$h(R)$ in Eq.~\eqref{eq:nb_compact} becomes $\tanh(\beta R)$.
For the same weak-backaction, first-order benchmark the entire
even-sector displacement curve at $T$ equals the both-parity curve
at $T/2$. Its peak moves to $k_{\rm B}T/D=0.89051$ while retaining
the same height. A dot confined to the odd sector has $b=0$, $n=1$,
and no stroke [Fig.~\ref{fig:parity_mirror}(a)]. These two limiting
preparations distinguish the effect of the parity equilibration
assumed in Fig.~\ref{fig:deltaX_temperature}(a).

A deterministic controller that supplies the same $b(\bm\theta)$
and $n(\bm\theta)$ reproduces $-\oint n\,db$, including the
temperature peak. The connected two-time occupation correlation
enters the force at the next order through the dimensionless
quantity $\mathcal C$ in Eq.~\eqref{eq:app_C_convolution}.
To isolate its contribution, use two counterclockwise circles with
centers $(\epsilon_c,D)$ and $(-\epsilon_c,D)$, and define
$H(\epsilon_c)=[\Delta X(\epsilon_c)-\Delta X(-\epsilon_c)]/2$.
For a gate-reflection-symmetric thermalizer, the first-order
displacements coincide. At $r=1/4$, Eq.~\eqref{eq:app_G2} gives
\begin{equation}
 \frac{H(\epsilon_c)}{a\ell r(1-r)\nu^2}
 =\oint_{\epsilon_c}\mathcal C\,db+O(\nu).
 \label{eq:mirror_signal}
\end{equation}
Here the subscript labels the center of the positively oriented
circle. The term is zero throughout the scalar projected model at
this order and resistance ratio, while it samples the frequency
dependence of the occupation noise in the operator calculation.
The interpretation depends on the spectrum of the controller:
classical occupation fluctuations can also contribute to a friction.

%%%%%%%%%%%%%%%%%%%%%%%%%%
%%%%%%%%%%%%%%%%%%%

The sign change in Fig.~\ref{fig:parity_mirror}(b) is a competition
between the nearly zero-frequency occupation fluctuations and the
transition at $2R/\hbar$. Only the latter carries the finite-frequency
cutoff factor in Eq.~\eqref{eq:app_C_ABS}. At $\epsilon_c/D=0.5$,
the diagonal term alone gives $0.01521$, while the broadband
transition term contributes $-0.06393$. For $\epsilon_c/D=0.5$,
the first-order normalized displacement is $0.20658$ on both loops.
At $\hbar\omega_c/D=2$, the magnitude of the half-difference is
about $0.0669|\nu|$ times this common physical displacement to leading
relative order. Varying $r$ away from $1/4$ adds
$(1-4r)\oint_{\epsilon_c}(n_0-1)^2\,db$ to the coefficient on the
right-hand side of Eq.~\eqref{eq:mirror_signal}.

\FloatBarrier

%%%%%%%%%%%%%%%%%%
\section{Discussion and conclusions}
\label{sec:discussion}
%%%%%%%%%%%%%%%%%%

The classical control-dependent hydrodynamic model \cite{Hayakawa2026}
identifies the independent resistance variation needed for propulsion.
The two oscillator environments studied here show how the form of the
microscopic coupling determines whether that variation survives in the
full axial balance. At fixed translational coefficients, the exact
derivative of the full bath shift integrates to zero in a periodic state,
including for an axial force with stationary memory. For the two-site
bath, tangential and radial coupling derivatives are orthogonal in the
local limit. Eliminating the oscillators with the occupation operator
retained recovers the resulting axial law at first order in the
modulation. The independent ABS pairing and occupation responses
then determine a curvature flux with an intermediate-temperature
maximum for the gapped control loop studied here.

The second-order correction to the local resistance samples the
ABS occupation spectrum with a frequency weight fixed by the tangential
bath [Eq.~\eqref{eq:app_C_convolution}]. Gate reflection cancels the
contribution of this connected spectrum to the centered loop. With the
prescribed shape and fixed baseline resistances of the benchmark, the
remaining second-order term rescales the displacement and leaves the
peak temperature unchanged through relative order $\nu$
(Sec.~\ref{app:centered_loop}). Mirrored off-axis loops recover the connected term under the
tuning in Eq.~\eqref{eq:mirror_signal}.

The main calculation describes deterministic quasistatic motion.
Bath vectors at different times can have nonzero tangential--radial
overlap. A finite-rate or fluctuating-shape calculation would need
the corresponding memory and noise. Examples of stochastic swimmer
dynamics and finite-rate pumping are given in
Refs.~\cite{Bregulla2014,Lau2009,Breuer2016,ville2021,FHHT,Funo2020}.
In a thermal mechanical realization, the harmonic shape width is
approximately $\sigma_x=(k_{\rm B}T/k_{\rm eff})^{1/2}$. The size
of the gap variation across this width is
$|\lambda_x|\sigma_x/\ell_x$. A large width compared with the mean
stroke need not suppress its ensemble average, and the local isothermal model in
Appendix~\ref{app:thermal_mech} recovers the same leading cycle mean
when the ABS responses vary weakly across that width. This check is
limited to the projected Markovian mobility. For a device one must also identify an occupation-sensitive
drag channel and controls that can vary the induced pairing at fixed
phase without axially clamping the moving object.
Engineered dynamics have also been explored in quantum active matter,
from individual-particle motion \cite{Antonov2025,Penner2025,Gipouloux2026,Steiner2026}
to collective effects \cite{Adachi2022,Takasan2024}. In the present mechanism
the controls explicitly drive a cycle and the pairing amplitude is a Gibbs-state
expectation. The split between diagonal and transition spectral weight in
Eq.~\eqref{eq:app_C_ABS} provides a quantitative comparison with
alternative models for the internal dynamics.

The two reflected circles in Appendix~\ref{app:finite_normal} touch at
$(\epsilon_0,\Delta_d)=(0,D)$, so they can be traversed as a single
closed stroke. Starting at the contact point, traverse the circle
centered at positive gate voltage counterclockwise and then the other
circle clockwise. Reversing the second traversal changes the sign of
its quasistatic displacement. The net displacement of this stroke is
therefore $\Delta X_{\rm pair}=\Delta X(+\epsilon_c)-\Delta X(-\epsilon_c)
=2H(\epsilon_c)$. The common first-order displacement cancels, leaving
an occupation-correlation contribution of order $\nu^2$ at $r=1/4$.
For the normal-lead model and stroke parameters of
Fig.~\ref{fig:finite_normal}, this composite stroke reverses direction
to leading order as the ABS half-width $\eta$ passes through
$\eta/D\simeq0.233$ at $\hbar\omega_c/D=0.35$. At the crossing the
two individual counterclockwise strokes give equal displacements to
this order and can each retain a finite drift.

A thermodynamic extension would include the work required to modulate
the bath amplitude, as well as shape-sector dissipation. These work and
dissipation observables are distinct from the mechanical curvature.
Relevant frameworks include stochastic energetics \cite{Sekimoto1998,Seifert2012},
geometric heat pumping \cite{ren,Wang2021}, and finite-time thermodynamic
geometry \cite{Brandner-Saito,Bhandari20,Abiuso20,Alonso21,Eglinton,Wang2024}.
Studies of geometric engines \cite{engine,Hino2021,Yoshii22,Yoshii2026}
provide examples of how the transported quantity and the work budget
can be related in a cyclic process.

\begin{acknowledgments}
The author thanks Jorge Kurchan for his suggestion of this problem.
This work was partially supported by the JSPS KAKENHI Grant No.~JP26K06960.
The author used OpenAI’s ChatGPT to assist with manuscript preparation, developing the finite-linewidth model, and implementing numerical calculations.
\end{acknowledgments}

\newpage
\appendix

%%%%%%%%
\section{Multicomponent quantum generalized Langevin equation}
\label{sec:QGLE}
%%%%%%%%%%%

In this section, we formulate the microscopic dynamics of the quantum
scallop. Our starting point is a quantum version of the Zwanzig model
\cite{Zwanzig1973,Ford1988}, in which the swimmer is described by two
mechanical collective coordinates: a center-of-mass coordinate and an
internal deformation coordinate. The former describes the translational
motion of the entire object, while the latter describes its internal
shape deformation.

A key point of the present formulation is that the mechanical deformation
coordinate and the quantum internal degree of freedom are conceptually
distinct. The former is represented by a canonical coordinate
$\hat{x}$, whereas the latter is described by a finite-dimensional
quantum system. They are coupled through an interaction Hamiltonian.
This separation allows us to retain the canonical mechanical structure
required for a generalized Langevin description while using a quantum
model, such as an Andreev bound-state (ABS) system, for the internal
degrees of freedom.

%%%%%%%%%%%
\subsection{System architecture and microscopic Hamiltonian}
\label{subsec:system_architecture}
%%%%%%%%%%%%

We consider a microscopic swimmer characterized by two mechanical
collective coordinates. The first is the center-of-mass position
$\hat{X}$, with conjugate momentum $\hat{P}$ and effective mass $M^*$.
The second is an internal deformation coordinate $\hat{x}$, with
conjugate momentum $\hat{p}_x$ and effective mass $m_x^*$.
The canonical commutation relations are
\begin{equation}
[\hat{X},\hat{P}]=i\hbar,
\qquad
[\hat{x},\hat{p}_x]=i\hbar.
\label{eq:canonical_commutation}
\end{equation}
The two mechanical coordinates commute with each other.

The internal deformation coordinate $\hat{x}$ should not be confused
with the quantum occupation or other operators acting on the internal
quantum Hilbert space. We denote the latter collectively by
$\hat{\bm{\tau}}$. The quantum internal system is controlled
by a set of externally prescribed parameters
\begin{equation}
\bm{\theta}(t)
=\bigl(\theta_1(t),\theta_2(t)\bigr).
\label{eq:control_parameters}
\end{equation}
For the ABS realization in Sec.~\ref{sec:quantum_control}, we will choose
\begin{equation}
\bm{\theta}
=(\epsilon_0,\Delta_d),
\label{eq:ABS_control_parameters}
\end{equation}
while the superconducting phase $\phi$ is kept fixed.

The total Hamiltonian is written as
\begin{equation}
\hat H_{\rm total}(t)
=\hat H_{\rm mech}
+
\hat H_{\rm in}(\hat{x},\hat{\bm{\tau}};
\bm{\theta}(t))
+
\hat H_{\rm bath}
+
\hat H_{\rm int,bath}.
\label{eq:H_total_general}
\end{equation}
Here $\hat H_{\rm mech}$ describes the mechanical degrees of freedom,
$\hat H_{\rm in}$ describes the quantum internal system together with
its coupling to the internal mechanical coordinate, and
$\hat H_{\rm bath}+\hat H_{\rm int,bath}$ describes the thermal
environment.

For the mechanical part, we take
\begin{equation}
\hat H_{\rm mech}
=\frac{\hat P^2}{2M^*}
+
\frac{\hat p_x^2}{2m_x^*}.
\label{eq:H_mech}
\end{equation}
Adding $U_{\rm m}(\hat x)$ to $\hat H_{\rm mech}$ adds $-U_{\rm m}'(\hat x)$ to the
shape force and leaves the bath elimination unchanged. We display the
bath derivation with this conservative term suppressed.

The internal quantum Hamiltonian depends on $\hat{x}$ because the
electronic or quantum state of the object is coupled to its mechanical
deformation. Schematically, we write
\begin{equation}
\hat H_{\rm in}
=\hat H_{\rm q}
(\hat{\bm{\tau}};\bm{\theta})
+
\hat H_{\rm q-m}
(\hat{x},\hat{\bm{\tau}};\bm{\theta}).
\label{eq:H_internal_decomposition}
\end{equation}
The precise form of $\hat H_{\rm q-m}$ depends on the microscopic
realization. For example, in a quantum-dot realization the deformation
may modulate the dot level,
\begin{equation}
\epsilon_d(\hat{x},\bm{\theta})
=\epsilon_0(\bm{\theta})
+
\lambda_\epsilon\hat{x},
\label{eq:epsilon_x_coupling}
\end{equation}
where $\lambda_\epsilon$ is a separate example of a gate-energy slope. The occupation $\hat n$ then produces a mechanical force. Importantly, $\hat{x}$ itself remains a mechanical
coordinate; it is not identified with $\hat n$.

To describe dissipation microscopically, we introduce a set of
independent harmonic oscillators labeled by $k$. The bath coordinates
and momenta are denoted by $\hat q_k$ and $\hat p_k$, respectively.
The bath is coupled simultaneously to $\hat X$ and $\hat x$:
\begin{equation}
\hat H_{\rm bath}
+
\hat H_{\rm int,bath}
=
\sum_k
\left[
\frac{\hat p_k^2}{2m_k}
+
\frac{m_k\omega_k^2}{2}
\left(
\hat q_k
-\frac{c_{k,X}}{m_k\omega_k^2}\hat X
-
\frac{c_{k,x}}{m_k\omega_k^2}\hat x
\right)^2
\right].
\label{eq:H_Zwanzig}
\end{equation}
The completed squares include counterterms that cancel the static
shift of the mechanical potential from the linear bath.

The total Hamiltonian therefore takes the explicit form
\begin{equation}
\hat H_{\rm total}(t)
=\frac{\hat P^2}{2M^*}
+
\frac{\hat p_x^2}{2m_x^*}
+
\hat H_{\rm in}
(\hat{x},\hat{\bm{\tau}};\bm{\theta}(t))
+
\sum_k
\left[
\frac{\hat p_k^2}{2m_k}
+
\frac{m_k\omega_k^2}{2}
\left(
\hat q_k
- \frac{c_{k,X}}{m_k\omega_k^2}\hat X
-
\frac{c_{k,x}}{m_k\omega_k^2}\hat x
\right)^2
\right].
\label{eq:H_total_multicomponent}
\end{equation}

This Hamiltonian contains three physically distinct layers:
the center-of-mass motion $(\hat X,\hat P)$, the internal mechanical
motion $(\hat x,\hat p_x)$, and the quantum internal state
$\hat{\bm{\tau}}$. The bath variables $\{\hat q_k,\hat p_k\}$
provide the environment responsible for dissipation and fluctuations.

%%%%%%%%%%%
\subsection{Heisenberg equations of motion}
\label{subsec:Heisenberg_equations}
%%%%%%%%%%%

We work in the Heisenberg picture. For an operator $\hat O(t)$ without
explicit time dependence, its equation of motion is
\begin{equation}
\frac{d\hat O(t)}{dt}
=\frac{i}{\hbar}
[\hat H_{\rm total}(t),\hat O(t)].
\label{eq:Heisenberg_general}
\end{equation}
When $\hat O$ has an explicit time dependence, the corresponding term
$\partial\hat O/\partial t$ must be added.

For each bath oscillator, the Heisenberg equations are
\begin{align}
\dot{\hat q}_k(t)
&=
\frac{\hat p_k(t)}{m_k},
\\
\dot{\hat p}_k(t)
&=
-m_k\omega_k^2\hat q_k(t)
+
c_{k,X}\hat X(t)
+
c_{k,x}\hat x(t).
\label{eq:bath_first_order}
\end{align}
Combining these equations gives
\begin{equation}
\ddot{\hat q}_k(t)
+
\omega_k^2\hat q_k(t)
=
\frac{c_{k,X}}{m_k}\hat X(t)
+
\frac{c_{k,x}}{m_k}\hat x(t).
\label{eq:bath_eom}
\end{equation}

The equations for the two canonical momenta are
\begin{align}
\dot{\hat P}(t)
&=
\sum_k c_{k,X}
\left[
\hat q_k(t)
-
\frac{c_{k,X}}{m_k\omega_k^2}\hat X(t)
-
\frac{c_{k,x}}{m_k\omega_k^2}\hat x(t)
\right],
\label{eq:P_dot}
\\
\dot{\hat p}_x(t)
&=
-\frac{\partial \hat H_{\rm in}}
{\partial\hat x}
+
\sum_k c_{k,x}
\left[
\hat q_k(t)
-
\frac{c_{k,X}}{m_k\omega_k^2}\hat X(t)
-
\frac{c_{k,x}}{m_k\omega_k^2}\hat x(t)
\right].
\label{eq:px_dot}
\end{align}

The first term on the right-hand side of Eq.~\eqref{eq:px_dot} is
particularly important. It is the generalized force exerted on the
internal mechanical coordinate by the quantum internal system:
\begin{equation}
\hat F_x^{\rm q}
=
-\frac{\partial\hat H_{\rm in}}{\partial\hat x}.
\label{eq:quantum_force_general}
\end{equation}
For example, if the deformation changes the quantum-dot level as in
Eq.~\eqref{eq:epsilon_x_coupling}, then $\hat F_x^{\rm q}=-\lambda_\epsilon\hat n$
for the corresponding contribution to the Hamiltonian.
Thus the quantum occupation can exert a mechanical force without being
itself identified with the mechanical coordinate.

%%%%%%%%%%%%
\subsection{Exact elimination of the Zwanzig bath}
\label{subsec:Zwanzig_elimination}
%%%%%%%%%%%%

The bath equation \eqref{eq:bath_eom} is linear and can therefore be
solved exactly. Using the method of variation of constants, we obtain
\begin{equation}
\begin{split}
\hat q_k(t)
={}&
\hat q_k(0)\cos(\omega_k t)
+
\frac{\hat p_k(0)}{m_k\omega_k}\sin(\omega_k t)
+
\frac{1}{m_k\omega_k}
\int_0^t dt'\,
\sin[\omega_k(t-t')]
\left[
c_{k,X}\hat X(t')
+
c_{k,x}\hat x(t')
\right].
\end{split}
\label{eq:qk_solution}
\end{equation}

Integration by parts for the last term yields:
For the translational coordinate,
\begin{equation}
\begin{split}
\int_0^t dt'\,
\sin[\omega_k(t-t')]\hat X(t')
={}&
\frac{1}{\omega_k}
\left[
\hat X(t)-\hat X(0)\cos(\omega_k t)
\right]
-
\frac{1}{\omega_k}
\int_0^t dt'\,
\cos[\omega_k(t-t')]\dot{\hat X}(t').
\end{split}
\label{eq:integration_by_parts_X}
\end{equation}
Similarly,
\begin{equation}
\begin{split}
\int_0^t dt'\,
\sin[\omega_k(t-t')]\hat x(t')
={}&
\frac{1}{\omega_k}
\left[
\hat x(t)-\hat x(0)\cos(\omega_k t)
\right]
-
\frac{1}{\omega_k}
\int_0^t dt'\,
\cos[\omega_k(t-t')]\dot{\hat x}(t').
\end{split}
\label{eq:integration_by_parts_x}
\end{equation}

Substituting Eqs.~\eqref{eq:integration_by_parts_X} and \eqref{eq:integration_by_parts_x} into Eq.~\eqref{eq:qk_solution} and moving the instantaneous $t$-dependent terms to the left-hand side, we obtain the shifted bath coordinate:
\begin{align}
\hat q_k(t)
&-
\frac{c_{k,X}}{m_k\omega_k^2}\hat X(t)
-
\frac{c_{k,x}}{m_k\omega_k^2}\hat x(t)
\nonumber
\\
&=
\left[
\hat q_k(0)
-
\frac{c_{k,X}}{m_k\omega_k^2}\hat X(0)
-
\frac{c_{k,x}}{m_k\omega_k^2}\hat x(0)
\right]
\cos(\omega_k t)
+
\frac{\hat p_k(0)}{m_k\omega_k}\sin(\omega_k t)\nonumber\\
&\quad-\int_0^t dt'\,
\frac{\cos[\omega_k(t-t')]}{m_k\omega_k^2}
\left[
c_{k,X}\dot{\hat X}(t')
+
c_{k,x}\dot{\hat x}(t')
\right].
\label{eq:q_eliminated}
\end{align}

This expression separates the bath contribution into two parts.
The first two terms depend only on the initial state of the bath and
will become the fluctuating force, whereas the last term depends on
the past history of the mechanical coordinates and produces the
dissipative memory kernel.

%%%%%%%%%%%%
\subsection{Multi-component quantum generalized Langevin equation}
\label{subsec:QGLE_derivation}
%%%%%%%%%%%%%

Substituting Eq.~\eqref{eq:q_eliminated} into
Eqs.~\eqref{eq:P_dot} and \eqref{eq:px_dot}, we obtain
\begin{align}
M^*\ddot{\hat X}(t)
&+
\int_0^t dt'\,
\gamma_{XX}(t-t')\dot{\hat X}(t')
+
\int_0^t dt'\,
\gamma_{Xx}(t-t')\dot{\hat x}(t')
=
\hat\xi_X(t),
\label{eq:GLE_X}
\\
m_x^*\ddot{\hat x}(t)
+
\frac{\partial\hat H_{\rm in}}{\partial\hat x}
&+
\int_0^t dt'\,
\gamma_{xX}(t-t')\dot{\hat X}(t')
+
\int_0^t dt'\,
\gamma_{xx}(t-t')\dot{\hat x}(t')
=
\hat\xi_x(t).
\label{eq:GLE_x}
\end{align}

Introducing the vectors $\hat{\bm q}(t) = (\hat X(t), \hat x(t))^T$ and $\hat{\bm\xi}(t) = (\hat\xi_X(t), \hat\xi_x(t))^T$, these equations can be written compactly as
\begin{equation}
\begin{pmatrix}
M^*\ddot{\hat X}(t)\\[3pt]
m_x^*\ddot{\hat x}(t)
+
\dfrac{\partial\hat H_{\rm in}}{\partial\hat x}
\end{pmatrix}
+
\int_0^t dt'\,
\bm{\gamma}(t-t')
\begin{pmatrix}
\dot{\hat X}(t')\\[3pt]
\dot{\hat x}(t')
\end{pmatrix}
=
\hat{\bm\xi}(t).
\label{eq:Final_GLE}
\end{equation}

The memory kernel is a $2\times2$ matrix,
\begin{equation}
\bm{\gamma}(t)
=
\begin{pmatrix}
\gamma_{XX}(t)&\gamma_{Xx}(t)\\
\gamma_{xX}(t)&\gamma_{xx}(t)
\end{pmatrix},
\label{eq:memory_matrix}
\end{equation}
with components
\begin{equation}
\gamma_{ij}(t)
=
\sum_k
\frac{c_{k,i}c_{k,j}}
{m_k\omega_k^2}
\cos(\omega_k t),
\qquad
i,j\in\{X,x\}.
\label{eq:gamma_sum}
\end{equation}

It is convenient to introduce the spectral-density matrix
\begin{equation}
J_{ij}(\omega)
=
\frac{\pi}{2}
\sum_k
\frac{c_{k,i}c_{k,j}}
{m_k\omega_k}
\delta(\omega-\omega_k).
\label{eq:spectral_density_matrix}
\end{equation}
Then
\begin{equation}
\gamma_{ij}(t)
=
\frac{2}{\pi}
\int_0^\infty
d\omega\,
\frac{J_{ij}(\omega)}{\omega}
\cos(\omega t).
\label{eq:memory_kernel_spectral}
\end{equation}

The cross kernels
$\gamma_{Xx}(t)$ and $\gamma_{xX}(t)$ are nonzero when the same bath
modes couple to both collective coordinates. In the present
microscopic model,
\begin{equation}
\gamma_{Xx}(t)
=
\gamma_{xX}(t),
\label{eq:reciprocal_memory_kernel}
\end{equation}
because both arise from the products $c_{k,X}c_{k,x}$.

The corresponding quantum noise operators are
\begin{equation}
\hat\xi_i(t)
=
\sum_k c_{k,i}
\left[
\left(
\hat q_k(0)
-
\frac{c_{k,X}}{m_k\omega_k^2}\hat X(0)
-
\frac{c_{k,x}}{m_k\omega_k^2}\hat x(0)
\right)
\cos(\omega_k t)
+
\frac{\hat p_k(0)}{m_k\omega_k}
\sin(\omega_k t)
\right],
\qquad
i\in\{X,x\}.
\label{eq:noise_operators}
\end{equation}

Equation~\eqref{eq:Final_GLE} is the central microscopic equation for
the mechanical part of the quantum scallop. It has a useful physical
interpretation. The first row describes the center-of-mass motion,
while the second row describes the internal deformation. The latter
is driven by the generalized force generated by the quantum internal
state through $\partial\hat H_{\rm in}/\partial\hat x$.

%%%%%%%%%%%%
\subsection{Fluctuation--dissipation relation}
\label{subsec:FDT}
%%%%%%%%%%%%%%

We next specify the statistical properties of the noise operators.
Use a displaced thermal bath preparation at temperature $T$.
The shifted initial bath positions and momenta have centered thermal
oscillator moments at $\beta=1/(k_{\rm B}T)$.
For the shifted bath coordinates appearing in
Eq.~\eqref{eq:H_Zwanzig}, the average fluctuating force vanishes:
\begin{equation}
\langle\hat\xi_i(t)\rangle_{\rm bath}=0.
\label{eq:noise_mean_zero}
\end{equation}

The symmetrized noise correlation function is
\begin{equation}
\frac{1}{2}
\left\langle
\left\{
\hat\xi_i(t),\hat\xi_j(t')
\right\}
\right\rangle_{\rm bath}
=
\frac{\hbar}{\pi}
\int_0^\infty d\omega\,
J_{ij}(\omega)
\coth\left(
\frac{\beta\hbar\omega}{2}
\right)
\cos[\omega(t-t')].
\label{eq:FDT_matrix}
\end{equation}

The factor $\coth(\beta\hbar\omega/2)$ is the characteristic quantum
fluctuation factor. In the classical high-temperature limit,
$\beta\hbar\omega\ll1$, it reduces to
$\coth(\beta\hbar\omega/2) \simeq 2/(\beta\hbar\omega)$,
and therefore
\begin{equation}
\frac{1}{2}
\left\langle
\left\{
\hat\xi_i(t),\hat\xi_j(t')
\right\}
\right\rangle_{\rm bath}
\simeq
\frac{2k_{\rm B}T}{\pi}
\int_0^\infty d\omega\,
\frac{J_{ij}(\omega)}{\omega}
\cos[\omega(t-t')].
\label{eq:FDT_classical_limit}
\end{equation}

This relation is the multi-component quantum fluctuation--dissipation
theorem. It shows that the same spectral-density matrix that determines
the dissipative memory kernel also determines the correlations of the
thermal fluctuations.

%%%%%%%%%%%%
\subsection{Ohmic and Markovian limit}
\label{subsec:Ohmic_limit}
%%%%%%%%%%%%%%

For sufficiently short bath memory, it is useful to consider an Ohmic
spectral density $J_{ij}(\omega) = \eta_{ij}\omega$ within the frequency range relevant to the mechanical dynamics.
In this limit, the memory kernel becomes local in time,
\begin{equation}
\gamma_{ij}(t)
\simeq
2\eta_{ij}\delta(t),
\label{eq:Ohmic_kernel}
\end{equation}
with the usual convention for the endpoint contribution in the
convolution integral. Consequently, the generalized Langevin equation
has a local friction term with matrix
\begin{equation}
\bm{\eta}
=
\begin{pmatrix}
\eta_{XX}&\eta_{Xx}\\
\eta_{xX}&\eta_{xx}
\end{pmatrix}.
\label{eq:friction_matrix}
\end{equation}

The quantum noise need not be white merely because the friction is local. The dissipative force is proportional to the instantaneous
velocity,
\begin{equation}
\bm F_{\rm diss}
=
-\bm{\eta}\,
\dot{\hat{\bm q}},
\label{eq:Markovian_dissipation}
\end{equation}
where $\dot{\hat{\bm{q}}}:=d\hat{\bm{q}}/dt$.
The off-diagonal elements $\eta_{Xx}$ and $\eta_{xX}$ describe the
dissipative coupling between translational and internal motion.

The shared bath modes generate the cross resistance entering
Eq.~\eqref{eq:G_general}.

%%%%%%%%%%
\subsection{Axial equation for fixed translational coefficients}
\label{app:fixed_memory}
%%%%%%%%%%%%

For the generalized shift in Eq.~\eqref{eq:Phi_state_dependent},
the oscillator solution and integration by parts apply with
$c_{k,X}\hat X+c_{k,x}\hat x$ replaced by $\hat\Phi_{ka}$.
Let $K_{ka}(u)=\cos(\omega_{ka}u)/(m_{ka}\omega_{ka}^2)$.
The constant axial derivative $\partial_X\hat\Phi_{ka}=c_{ka,X}$
then gives, in the stationary-history formulation,
\begin{equation}
\begin{split}
 M^*\ddot{\hat X}(t)=\hat\xi_X(t)
 &-\sum_{ka}c_{ka,X}\!\int_0^\infty\! du\,K_{ka}(u)%\\
 %&\quad\times
 \left[c_{ka,X}\dot{\hat X}
 +c^{(0)}_{ka,x}\dot{\hat x}
 +c^{(n)}_{ka,x}\frac{d(\hat n\hat x)}{dt}\right]_{t-u}.
\end{split}
\label{eq:fixed_memory_operator}
\end{equation}
The kernel is interpreted in the continuum limit used to define
the DC drag. In a periodic mean state, averaging over one period
annihilates the last two derivatives after every time shift $u$.
With zero mean acceleration, zero period-average homogeneous force,
and positive axial DC drag, the mean axial drift is zero. The
occupation and shape enter this argument through the joint expectation
$\langle\hat n\hat x\rangle$.

%%%%%%%%%%%%%%%%%%%%%
\section{Two-site bath elimination with the occupation operator}
\label{app:operator_elimination}
%%%%%%%%%%%%%%%%%%%

We calculate the mean axial force on slow, prescribed classical
trajectories of the sites. This procedure yields the constitutive law used in the deterministic
force-free calculation. The cosine
and sine oscillators within each pair are identical. The ABS has a
separate fast thermalization mechanism; at zero modulation it is
independent of the mechanical oscillator baths on the prescribed
trajectories. We assume no applied axial force.

%%%%%%%%%%%%
\subsection{Exact oscillator elimination and the first-order force}
\label{app:first_order}
%%%%%%%%%%%

For site 2, write \(s(t)=X(t)+\ell x(t)\),
\(\psi(t)=\kappa s(t)\), and
\(\hat\Lambda(t)=\Lambda_{20}[1+\nu\hat n(t)]\).
Let \(\hat{\bm Q}_k\) and \(\hat{\bm P}_k\) denote the coordinate and
momentum vectors of its two oscillators. Suppressing the site index,
the oscillator Hamiltonian and its axial force are
\begin{align}
 H_{\rm bath,2}
 &=\sum_k\left[\frac{\hat{\bm P}_k^2}{2m_k}
 +\frac{m_k\omega_k^2}{2}
 \left|\hat{\bm Q}_k-
 \frac{c_k\hat\Lambda\,\bm e(\psi)}{m_k\omega_k^2}\right|^2\right],
 \label{eq:app_hamiltonian}\\
 \hat F_{X,2}
 &=-\partial_X H_{\rm bath,2}
 =\kappa\sum_k c_k\,
 \operatorname{Sym}\!\left(\hat\Lambda,
             \bm e_\perp(\psi)\cdot\hat{\bm Q}_k\right),
 \label{eq:app_axial_force}
\end{align}
where \(\operatorname{Sym}(A,B)=(AB+BA)/2\).
Here \(\bm e_\perp=\partial_\psi\bm e\). The counterterm
\(c_k^2\hat\Lambda^2/(2m_k\omega_k^2)\) has no axial derivative.
The bath equation is a linear oscillator equation with operator source
\(\hat{\bm\Phi}_k(t)=c_k\hat\Lambda(t)\bm e(\psi(t))\).
After solving the equation and integrating the retarded integral by
parts, one obtains
\begin{equation}
 \hat{\bm Q}_k(t)=
 \frac{\hat{\bm\Phi}_k(t)}{m_k\omega_k^2}
 +\hat{\bm\xi}_k(t)
 -\int_0^\infty du\,
 \frac{\cos(\omega_k u)}{m_k\omega_k^2}
 \dot{\hat{\bm\Phi}}_k(t-u).
 \label{eq:app_osc_eliminated}
\end{equation}
This is the stationary-history form of oscillator elimination
\cite{Zwanzig1973,Ford1988}. The homogeneous term
\(\hat{\bm\xi}_k\) includes the shifted initial data in a finite
initial-time formulation; we discard preparation transients and
take the unmodulated homogeneous force noise to have zero mean.
The instantaneous shift drops out of the axial projection.

Define \(K(u)=\sum_k c_k^2\cos(\omega_k u)/(m_k\omega_k^2)\) and
\(\delta\psi=\psi(t)-\psi(t-u)\). The identities
\(\bm e_\perp(\psi(t))\cdot\bm e_\perp(\psi(t-u))=\cos\delta\psi\) and
\(\bm e_\perp(\psi(t))\cdot\bm e(\psi(t-u))=-\sin\delta\psi\)
give the history force, in addition to the homogeneous force,
\begin{align}
 \hat F_{X,2}^{\rm hist}(t)
 ={}&-\kappa^2\int_0^\infty du\,K(u)\cos\delta\psi\,
 \operatorname{Sym}\!\big(\hat\Lambda(t),\hat\Lambda(t-u)\big)
 \dot s(t-u) \nonumber\\
 &+\kappa\int_0^\infty du\,K(u)\sin\delta\psi\,
 \operatorname{Sym}\!\big(\hat\Lambda(t),\dot{\hat\Lambda}(t-u)\big).
 \label{eq:app_history_force}
\end{align}
The symmetrization preserves Hermiticity after decomposing the
equal-time force into unequal-time operators. This step does not
replace \(\hat n\) with a number.

At order \(\nu\), each product in Eq.~\eqref{eq:app_history_force}
contains at most one occupation insertion. Writing
\(\bar n(t)=\langle\hat n(t)\rangle_{\nu=0}\) along the prescribed
history therefore gives
\begin{align}
 \langle F_{X,2}(t)\rangle
 ={}&-\kappa^2\Lambda_{20}^2\int_0^\infty du\,K(u)\cos\delta\psi\,
 [1+\nu(\bar n(t)+\bar n(t-u))]\dot s(t-u) \nonumber\\
 &+\kappa\Lambda_{20}^2\nu\int_0^\infty du\,K(u)\sin\delta\psi\,
 \dot{\bar n}(t-u) + O(\nu^2).
 \label{eq:app_first_order_memory}
\end{align}
The occupation-dependent homogeneous noise term is already
proportional to \(\nu\). Its linear contribution has zero mean by
independence at \(\nu=0\), for the prepared bath and the prescribed
mechanical paths. Correlations with this noise need not vanish at
higher orders or for a fluctuating mechanical trajectory.

Let \(\Omega\) be the inverse protocol timescale, with the control
loop shape and its amplitude fixed as \(\Omega\to0\). For a bath with
integrable memory and a finite absolute first moment,
\(\delta\psi=O(u\Omega)\); the last integral in
Eq.~\eqref{eq:app_first_order_memory} is thus \(O(\nu\Omega^2)\).
In the first integral, replacing the velocity and occupation by
their instantaneous values affects the force only beyond linear
order in \(\Omega\). Fast ABS relaxation then permits
\(\bar n=n_0+O(\Omega\tau_{\rm ABS})\), where \(\tau_{\rm ABS}\) is
the relaxation time and \(n_0\) the unmodulated Gibbs mean at the
instantaneous \(x,\bm\theta\). Thus, through first order in
\(\nu\) and to leading order in \(\Omega\),
\begin{equation}
 \langle F_{X,2}\rangle
 =-\gamma_{20}(1+2\nu n_0)\dot s,\qquad
 \gamma_{20}=\kappa^2\Lambda_{20}^2\int_0^\infty K(u)\,du .
 \label{eq:app_local_force}
\end{equation}
The amplitude-derivative force need not be zero at finite driving
rate. It is absent at the order determining the quasistatic loop
displacement. Unlike in Eq.~\eqref{eq:generalized_connection_xn},
there is no contribution proportional to \(dn_0\) alone.

%%%%%%%%%%%
\subsection{Frozen equilibrium: second-order axial resistance}
\label{app:second_order}
%%%%%%%%%%

At a frozen \(s\), rotate each oscillator pair into radial and
tangential coordinates. The tangential oscillator Hamiltonian is
free and independent of the ABS, the shifted radial bath, and
the ABS thermalizer. We assume the latter does not directly couple
to the tangential modes, and that all fast sectors are at the same
temperature when the controls are frozen. Tangential inversion is
a symmetry: \(\hat F_{X,2}\) is odd, whereas the control forces at
fixed site position are even. Thus the corresponding retarded cross
responses vanish, including at nonzero \(\nu\), in the frozen
linear-response problem. Each site has its own such inversion,
so the different sites have no mutual axial response in their site
coordinates. An axial displacement of a site, in contrast, couples
to its own odd force.

Set \(\hat B_t=\sum_k c_k\hat Q_{t,k}\) for site 2, so that the axial
force is \(\kappa\Lambda_{20}(1+\nu\hat n)\hat B_t\).
For the convention
\begin{equation}
 S_{AB}(\omega)=\int_{-\infty}^{\infty}dt\,
 e^{i\omega t}\langle\hat A(t)\hat B(0)\rangle_{\rm eq},
 \label{eq:app_spectral_convention}
\end{equation}
the equilibrium fluctuation--dissipation relation gives
\(\gamma_2=\beta S_{F F}(0)/2\), assuming the continuum bath has a
regular zero-frequency force spectrum and taking the low-frequency
limit before making a narrow-line approximation \cite{Kubo1957}.
This follows from the factor
\((1-e^{-\beta\hbar\omega})/(2\hbar\omega)\) relating
\(S_{F F}(\omega)\) to the dissipative resistance at frequency
\(\omega\). The force spectrum is connected automatically because
its frozen tangential mean vanishes.

The unmodulated radial bath can be shifted by the constant
\(c_k\Lambda_{20}/(m_k\omega_k^2)\). In those shifted coordinates
the first-order perturbation is proportional to
\(-\nu\hat n\sum_k c_k\hat Q_{r,k}^{\rm shifted}\).
This bath coordinate has zero unmodulated mean and is independent
of the ABS at \(\nu=0\). The first-order thermal perturbation to
\(\langle\hat n\rangle\) therefore vanishes, even if \(\hat n\) does
not commute with the ABS Hamiltonian. Factoring the tangent
correlation out of the force correlation then yields
\begin{align}
 \frac{\gamma_2}{\gamma_{20}}
 &=1+2\nu n_0+\nu^2(n_0^2+\mathcal C)+O(\nu^3),\\
 \mathcal C
 &=\int_{-\infty}^\infty \frac{d\omega}{2\pi}\,
 S_{\delta n\,\delta n}^{(0)}(\omega)
 \frac{S_t(-\omega)}{S_t(0)},\qquad
 \delta\hat n=\hat n-n_0,\quad S_t=S_{B_t B_t}.
 \label{eq:app_C_convolution}
\end{align}
Here \(\gamma_{20}=\beta\kappa^2\Lambda_{20}^2 S_t(0)/2\),
consistent with Eq.~\eqref{eq:app_local_force}. The correlation
must be taken in the unmodulated fast system, including its
thermalizer if the ABS lines are broadened. Simply inserting
\(\langle(1+\nu\hat n)^2\rangle\) in the Ohmic friction would miss
the frequency weighting.

For an explicit benchmark, let the tangent spectral density be
\(J_t(\omega)=\eta_t\omega f(\omega)\) for \(\omega>0\), with
\(f(0)=1\) and \(0\leq f\leq1\).
For \(\omega>0\), \(S_t(\omega)=2\hbar J_t(\omega)/
(1-e^{-\beta\hbar\omega})\). Pairing the positive and negative occupation
frequencies by detailed balance in Eq.~\eqref{eq:app_C_convolution}
weights their combined equal-time variance by
\(f(\omega)\,\beta\hbar\omega/\sinh(\beta\hbar\omega)\).
The weight at zero frequency is one, so
\(0\leq\mathcal C\leq\operatorname{Var}_0(n)\).
In the weak-backaction ABS of Eq.~\eqref{eq:nb_compact}, the even
levels are at \(\epsilon_0\pm R\) and the two odd levels at
\(\epsilon_0\). The odd levels have \(n=1\). Put
\(t_R=\tanh(\beta R/2)\) and \(p_{\rm even}=(1+t_R^2)/2\), the
total equilibrium weight of the even sector. The connected
diagonal occupation weight is
\((\epsilon_0/R)^2(p_{\rm even}-t_R^2)\).
The two matrix elements between the even levels carry total
weight \((\Delta_d/R)^2 p_{\rm even}\) and frequency magnitude
\(2R/\hbar\); the occupation does not connect the two parity sectors.
For linewidths narrow compared with the relevant thermal and
spectral scales this gives
\begin{equation}
 \mathcal C=
 \frac{\epsilon_0^2}{R^2}\frac{1-t_R^2}{2}
 +\frac{\Delta_d^2}{R^2}\frac{1+t_R^2}{2}
 f(2R/\hbar)\frac{2\beta R}{\sinh(2\beta R)} .
 \label{eq:app_C_ABS}
\end{equation}
The slow-driving limit still requires equilibration between the
two parities. The narrow-line calculation treats the corresponding
population spectrum as concentrated near zero; it does not require
the relaxation rate to be identically zero. A sufficient hierarchy
for the finite-cutoff examples is $\Omega\ll\Gamma_{\rm p}$ and
$\hbar\Gamma\ll\min(k_{\rm B}T,2R,\hbar\omega_c)$ on the loop,
where $\Gamma_{\rm p}$ is the parity equilibration rate and
$\Gamma$ bounds the relevant population and transition linewidths.

%%%%%%%%%%
\subsection{Second-order displacement for the centered loop}
\label{app:centered_loop}
%%%%%%%%%%%%%%%

Let \(r=\gamma_{20}/(\gamma_{10}+\gamma_{20})\). With fixed baseline
drags, insertion of Eq.~\eqref{eq:app_C_convolution} into the ratio
\(G=\ell\gamma_2/(\gamma_{10}+\gamma_2)\) gives
\begin{equation}
 G=\ell\left[r+2\nu r(1-r)n_0+
 \nu^2 r(1-r)\{(1-4r)n_0^2+\mathcal C\}\right]+O(\nu^3).
 \label{eq:app_G2}
\end{equation}
For the prescribed shape \(x=-ab\), \(b\) and \(\mathcal C\) are
even in \(\epsilon_0\), while \(n_0-1\) is odd. Evenness of
\(\mathcal C\) also holds with broadened lines if the thermalizer
respects the gate-reflection symmetry exchanging \(n\) with \(2-n\).
Gate reflection reverses the orientation of the centered loop.
Consequently \(\oint\mathcal C\,db=0\) and
\(\oint n_0^2\,db=2\oint n_0\,db\). If
\(\Delta X_{[1]}=2a\ell\nu r(1-r)\oint n_0\,db\) is the
leading displacement, the second-order result is
\begin{equation}
 \Delta X=\big[1+(1-4r)\nu\big]\Delta X_{[1]}+O(\nu^3).
 \label{eq:app_centered_correction}
\end{equation}
The factor in brackets is independent of temperature for the
baseline drags used here. Thus the order-\(\nu\) shift of the
peak temperature relative to Fig.~\ref{fig:deltaX_temperature}(a)
vanishes. This is a symmetry result at the order retained, not an
all-orders equality of the two friction laws.

For example, at \(A/D=0.5\) and \(k_{\rm B}T/D=0.44525695\),
periodic quadrature gives \(\oint n_0\,db=-0.2604020872\)
and \(\oint n_0^2\,db=-0.5208041745\). For
\(f(\omega)=\exp(-\omega/\omega_c)\) with
\(\hbar\omega_c/D=0.35,\,2,\,\infty\), the respective maxima of
\(\mathcal C\) on the loop are \(0.06430,\,0.18358,\,0.30268\),
although its flux is zero in all three cases. The exponential
frequency cutoff in this numerical example is used for the frozen
resistance. Its time kernel is proportional to
$\omega_c/(1+\omega_c^2 u^2)$ and has a divergent absolute first
moment. The $O(\nu\Omega^2)$ bound in Sec.~\ref{app:first_order}
applies directly to the finite Drude cutoffs in
Fig.~\ref{fig:parity_mirror}(b), whose time kernels decay exponentially.
For the exponential frequency cutoff, integrability and dominated
convergence still make the amplitude-derivative mean force
$o(\nu\Omega)$ at first order in $\nu$.
A diagnostic uses two otherwise identical counterclockwise loops
centered at opposite nonzero gate values. Their displacement
half-difference removes the first-order curve. At \(r=1/4\) it also
removes the \(n_0^2\) part in Eq.~\eqref{eq:app_G2}, isolating
\(a\ell r(1-r)\nu^2\oint_{+\epsilon_0}\mathcal C\,db\) to this order.

%%%%%%%%%%%%
\section{ABS equilibrium derivatives and finite-loop evaluation}
\label{sec:explicit_abs}
\subsection{Stationary state and shape derivatives}
%%%%%%%%%

At fixed $(x,\bm\theta)$, the separate ABS thermalizer can be
modeled by a Gorini--Kossakowski--Sudarshan--Lindblad generator
$\mathcal L_{x,\bm\theta}$, with
$\dot{\hat\rho}=\mathcal L_{x,\bm\theta}[\hat\rho]$.
We assume detailed balance and a unique normalized stationary state
over both parities. At zero modulation of the mechanical bath,
\begin{equation}
\mathcal L_{x,\bm\theta}[\hat\rho_{\rm ss}]=0,\qquad
\hat\rho_{\rm ss}=Z^{-1}e^{-\beta\hat H_{\rm in}},\qquad
Z=\operatorname{Tr}e^{-\beta\hat H_{\rm in}} .
\end{equation}

In the even-parity basis $\{|0\rangle,d_\uparrow^\dagger d_\downarrow^\dagger|0\rangle\}$,
\begin{equation}
H_{\rm even}(x;\bm\theta)=
\begin{pmatrix}
0 & -\Delta_x e^{-i\phi}\\
-\Delta_x e^{i\phi} & 2\epsilon_0
\end{pmatrix},
\end{equation}
where $\Delta_x$ is defined by Eq.~\eqref{eq:H_in_compact}. Introducing
\begin{equation}
R_x=\sqrt{\epsilon_0^2+\Delta_x^2},
\end{equation}
the even-parity energies are $E_\pm=\epsilon_0\pm R_x$, while the two odd-parity states have energy $\epsilon_0$. The partition function is
\begin{equation}
Z=2e^{-\beta\epsilon_0}[1+\cosh(\beta R_x)].
\end{equation}
Using $b=\beta^{-1}\partial_{\Delta_x}\ln Z$ at fixed $\epsilon_0$, we obtain
\begin{equation}
\langle\hat B\rangle_{\rm ss}
=\frac{\Delta_x}{R_x}\tanh\left(\frac{\beta R_x}{2}\right),
\label{eq:Bss_explicit_new}
\end{equation}
The stationary occupation is obtained from $\langle\hat n\rangle_{\rm ss}=-\beta^{-1}\partial_{\epsilon_0}\ln Z$ at fixed $\Delta_x$:
\begin{equation}
n_{\rm ss}(\epsilon_0,\Delta_x)
=1-\frac{\epsilon_0}{R_x}\tanh\left(\frac{\beta R_x}{2}\right).
\label{eq:nss_explicit_new}
\end{equation}
The corresponding force on the shape coordinate is
\begin{equation}
F_{x,\rm ss}^{\rm q}
=\lambda_x f'(x)
\frac{\Delta_x}{R_x}\tanh\left(\frac{\beta R_x}{2}\right).
\label{eq:Fq_explicit_new}
\end{equation}
To evaluate the shape susceptibility, differentiate the pairing response.
\begin{align}
\frac{\partial b}{\partial\epsilon_0}
&=-\frac{\epsilon_0\Delta_x}{R_x^3}
\tanh\left(\frac{\beta R_x}{2}\right)
+\frac{\beta\epsilon_0\Delta_x}{2R_x^2}
{\rm sech}^2\left(\frac{\beta R_x}{2}\right),\\
\frac{\partial b}{\partial\Delta_x}
&=\frac{\epsilon_0^2}{R_x^3}
\tanh\left(\frac{\beta R_x}{2}\right)
+\frac{\beta\Delta_x^2}{2R_x^2}
{\rm sech}^2\left(\frac{\beta R_x}{2}\right).
\end{align}
Using $\partial\Delta_x/\partial\epsilon_0=0$, $\partial\Delta_x/\partial\Delta_d=1$, and $\partial\Delta_x/\partial x=\lambda_x f'(x)$, one obtains
\begin{align}
(\partial_{\epsilon_0}F_{x,\rm ss}^{\rm q})_x
&=\lambda_x f'(x)\frac{\partial b}{\partial\epsilon_0},\\
(\partial_{\Delta_d}F_{x,\rm ss}^{\rm q})_x
&=\lambda_x f'(x)\frac{\partial b}{\partial\Delta_x},\\
\partial_xF_{x,\rm ss}^{\rm q}
&=\lambda_x f''(x)b
+\lambda_x^2[f'(x)]^2\frac{\partial b}{\partial\Delta_x}.
\end{align}
Together with Eq.~\eqref{eq:B_corrected}, these equations determine $B_{\epsilon_0}$ and $B_{\Delta_d}$ for any specified $U_{\rm m}(x)$ and $f(x)$.

%%%%%%%%%%%
\subsection{Jacobian and the small-loop expansion}
\label{app:jacobian}
%%%%%%%%%%%

In the weak-backaction benchmark
\begin{equation}
 b=\frac{\Delta_d}{R}h(R),\qquad n=1-\frac{\epsilon_0}{R}h(R),
 \qquad h(R)=\tanh(\beta R/2),\quad R=\sqrt{\epsilon_0^2+\Delta_d^2}.
 \label{eq:nb_compact}
\end{equation}
For polar coordinates $(\epsilon_0,\Delta_d)=(R\cos\alpha,R\sin\alpha)$,
the determinant of $\partial(b,n)/\partial(R,\alpha)$ is
\begin{equation}
\det\begin{pmatrix}
 h'(R)\sin\alpha & h(R)\cos\alpha\\
 -h'(R)\cos\alpha & h(R)\sin\alpha
\end{pmatrix}=h(R)h'(R).
\end{equation}
Since the Jacobian of the polar map is $R$, the bracket in
Eq.~\eqref{eq:F_analytic_minimal} is $h(R)h'(R)/R$.
At fixed finite temperature this expression has the continuous
value $\beta^2/4$ at $R=0$. For $\beta R\ll1$, it equals
$\beta^2/4+O(\beta^4 R^2)$. The exponential cold-limit
estimate is uniform on a disk with positive minimum $R$.

For a counterclockwise circle of radius $A$ around
$(\bar\epsilon_0,\bar\Delta_d)$, let $F_c$ be the curvature at the
center. The first moments of a centered disk vanish and each
diagonal second moment is $\pi A^4/4$. Consequently, for a smooth
curvature,
\begin{equation}
 \Delta X=\pi A^2 F_c+
 \frac{\pi A^4}{8}(\partial_{\epsilon_0}^2+\partial_{\Delta_d}^2)F_c
 +O(A^6).
 \label{eq:small_area_new}
\end{equation}
The differential operator acts on the curvature before evaluation
at the center. At $(0,D)$ with $D>0$, setting $y=\beta D/2$ gives
$D^2F_c/(-ag_n)=y\tanh y\,\operatorname{sech}^2 y$.
The maximum satisfies
$1/y=3\tanh y-1/\tanh y$. The left-hand side decreases with $y$,
and the right-hand side increases. This gives the unique positive
solution $\beta D=2.019113\ldots$.

%%%%%%%%%%%%%%%%
\subsection{Finite-loop quadrature}
%%%%%%%%%%%%%

For the disk of Eq.~\eqref{eq:numerical_loop}, write
$\epsilon_0=\rho\cos\varphi$ and
$\Delta_d=D+\rho\sin\varphi$. Integrating the normalized curvature
requires the area measure $\rho\,d\rho\,d\varphi$. We use 96
Gauss--Legendre radial nodes on $[0,A]$ and 720 equally spaced
angular nodes. A second evaluation uses 8192 periodic boundary
nodes in $\Delta X/(-ag_n)=-\oint n\,db$.
For that evaluation define $b_\epsilon$ and $b_\Delta$ as the
two partial derivatives of $b$ from the formulas above, evaluated at
$\Delta_x=\Delta_d$. Then
$db/d\varphi=A(-b_\epsilon\sin\varphi+b_\Delta\cos\varphi)$.
Both quadratures agree within $3\times10^{-13}$ in dimensionless
displacement for the checked radii and temperatures. For the two
partial contributions of the fixed-coefficient bath, the same
boundary quadrature integrates $-n\,db$ and $-b\,dn$ separately.

%%%%%%%%%%
\subsection{Isothermal ensemble mean in a local mechanical model}
\label{app:thermal_mech}
%%%%%%%%%%

A separate check of the deterministic benchmark is possible for
classical thermal mechanics with the instantaneous projected
resistance of Eq.~\eqref{eq:site_force}. Use the isothermal
Smoluchowski current for coordinates $q=(X,x)$,
$J_i=-\sum_j M_{ij}(P\partial_j U_{\rm eff}
+k_{\rm B}T\partial_j P)$, where $M=\zeta^{-1}$ and
$U_{\rm eff}=kx^2/2-k_{\rm B}T\ln Z(\epsilon_0,\Delta_d+c x)$
with $c=\lambda_x/\ell_x$. This comparison assumes a common
temperature, a local mobility, translation invariance, and vanishing
boundary currents at infinity. Write $j_x(x,t)=\int J_x\,dX$.
After integration over $X$ the translational probability-gradient
terms drop out, so the two rows have the same scalar driving
factor. Since $M_{Xx}/M_{xx}=-\zeta_{Xx}/\zeta_{XX}=-G$,
\begin{equation}
 \frac{d\langle X\rangle}{dt}=-\int G(x,\bm\theta)j_x(x,t)\,dx,
 \qquad \frac{d\langle x\rangle}{dt}=\int j_x(x,t)\,dx .
 \label{eq:thermal_current}
\end{equation}
At $c=0$ the harmonic equilibrium shape distribution is independent
of the controls and $j_x=0$ in the periodic state. At first order
in $c$, the term $-c b(\epsilon_0,\Delta_d)x$ in $U_{\rm eff}$
translates this Gaussian to a mean $c b/k$ in the quasistatic limit.
In the term linear in $\nu$ in $G$, one can therefore evaluate
$n$ at $c=0$ when extracting the coefficient of $\nu c$ in
Eq.~\eqref{eq:thermal_current}. The constant $G_0$ integrates to
zero around the cycle. The result at joint leading order is
\begin{equation}
 \Delta\langle X\rangle=-g_n\frac{c}{k}\oint n\,db
                         =a g_n\oint n\,db.
\end{equation}
The expansion requires $|c|(k_{\rm B}T/k)^{1/2}$ to be small on the
energy scale on which the ABS responses vary. It permits a thermal
width larger than the mean stroke. Memory, quantum mechanical shape
noise, and the second-order operator correction require additional
dynamics beyond this local projected model.

%%%%%%%%%%%%%%
\section{Finite occupation linewidth from an equilibrium normal lead}
\label{app:finite_normal}
%%%%%%%%%%%%

How much thermalization can the bandwidth-dependent sign change tolerate?
We couple the dot to an equilibrium normal-metal reservoir and compute
both its static shape response and its connected occupation spectrum.
For the reflected circles of Fig.~\ref{fig:parity_mirror} (b), the two Drude bandwidths give
opposite signs at weak hybridization. The narrow-band signal crosses
zero at a single-particle half-width of approximately $0.233D$ in the
scan below. The model and calculation specifying this scale follow.

%%%%%%%%
\subsection{Parity exchange and static response}
%%%%%%%%

In addition to the induced singlet pairing on the dot, take
\begin{equation}
 H_N+H_T=\sum_{k\sigma}\xi_k c^\dagger_{k\sigma}c_{k\sigma}
 +\sum_{k\sigma}(v c^\dagger_{k\sigma}d_\sigma+
 v^* d^\dagger_\sigma c_{k\sigma}).
\end{equation}
The lead has the same chemical potential and temperature as the
superconducting environment. A single tunneling event changes the
local dot parity. We assume a flat particle--hole symmetric density
of states $\rho_N$ per spin, spin-independent $v$, and no dependence
of $H_T$ on position or on the external controls. 
Thus, this electronic reservoir contributes no direct axial force. Its energy half-width $\eta=\pi\rho_N|v|^2$ is independent of the mechanical bath cutoff $\hbar\omega_c$. This is the noninteracting, large-superconducting-gap limit of a normal-lead--dot--superconductor device (see Ref. \cite{Branski2013}).
The wide normal band and large parent gap are assumed throughout.
We work to leading order in electromechanical backaction.

Choose the superconducting phase to be zero and put
$\Psi=(d_\uparrow,d^\dagger_\downarrow)^{\mathsf T}$,
$h_d=\epsilon_0\tau_z-\Delta_d\tau_x$ and
$R=(\epsilon_0^2+\Delta_d^2)^{1/2}$, with $\tau_i$ Pauli matrices.
The wide-band self-energy is $-i\eta\mathbf 1$. The spectral measure
of the retarded propagator $(E+i\eta-h_d)^{-1}$ is
\begin{equation}
 A(E)=\sum_{s=\pm}P_s L_s(E),\qquad
 P_s=(1+s h_d/R)/2,\quad
 L_s(E)=\frac{\eta/\pi}{(E-sR)^2+\eta^2}.
\end{equation}
Each $L_s$ integrates to unity. Writing $F(E)=(1+e^{\beta E})^{-1}$,
the equilibrium one-particle density matrix is $\int F(E)A(E)dE$.
With $b_\eta=\langle\Psi^\dagger\tau_x\Psi\rangle$ and
$n_\eta=1+\langle\Psi^\dagger\tau_z\Psi\rangle$ this gives
\begin{align}
 b_\eta&=\Delta_d h_\eta/R,\qquad n_\eta=1-\epsilon_0 h_\eta/R,\\
 h_\eta&=\int F(E)[L_-(E)-L_+(E)]\,dE
 =\frac{2}{\pi}\operatorname{Im}\psi\!\left(\frac12+
             \frac{\eta+iR}{2\pi k_{\rm B}T}\right),
\end{align}
where $\psi$ is the digamma function. As $\eta\to0^+$,
$h_\eta\to\tanh(\beta R/2)$. At finite coupling the equilibrium
reduced dot state differs from the bare-dot Gibbs state. In
particular, the displacement must use $db_\eta$ for this model.
We take the quasistatic limit at each finite $\eta$ before taking
the narrow-line limit. The retarded one-particle amplitude decays on
the time scale $\hbar/\eta$. A single exponential for the occupation
correlator is unnecessary.

\subsection{Occupation noise and the resistance integral}
Using the full equilibrium Gaussian state, Wick contraction gives the
unsymmetrized, connected noise
\begin{align}
 S_{nn}^{c}(\omega)
 &=2\pi\hbar\sum_{st}M_{st}\int dE\, L_s(E)L_t(E+\hbar\omega)
             F(E)[1-F(E+\hbar\omega)],\\
 M_{st}&=\operatorname{Tr}(P_s\tau_zP_t\tau_z)
 =\begin{cases}\epsilon_0^2/R^2,&s=t,\\
                 \Delta_d^2/R^2,&s\ne t.\end{cases}
\end{align}
The constant in $\hat n=1+\Psi^\dagger\tau_z\Psi$ drops out of the
connected correlation. This two-component spinor already accounts for
both spin states. Exchanging the two energies gives
$S_{nn}^{c}(-\omega)=e^{-\beta\hbar\omega}S_{nn}^{c}(\omega)$,
including in the line tails. In the absence of Fermi factors the
convolution of two Lorentzians has energy half-width $2\eta$; the
thermal factors shape both the low-frequency peak and the two
transition peaks centered near $\hbar\omega=\pm2R$.

For the Drude bath put $E_c=\hbar\omega_c$, $w=E'-E$, and
$W_c(w)=[1+(w/E_c)^2]^{-1}\beta w/(e^{\beta w}-1)$ with $W_c(0)=1$.
This is the unsymmetrized tangential noise ratio $S_t(-w/\hbar)/S_t(0)$.
Inserting the occupation noise into the frozen resistance gives
\begin{equation}
 \mathcal C_\eta=\sum_{st} M_{st}\iint dE\,dE'\,
 L_s(E)L_t(E') F(E)[1-F(E')] W_c(E'-E).
 \label{eq:finite_normal_C}
\end{equation}
Replacing $L_s$ by $\delta(E-sR)$ recovers the diagonal weight
$(\epsilon_0/R)^2(1-h_0^2)/2$ and the transition weight
$(\Delta_d/R)^2(1+h_0^2)/2$ multiplied by
$[1+(2R/E_c)^2]^{-1}2\beta R/\sinh(2\beta R)$.
This also fixes the absolute normalization of the broadened spectrum.

%%%%%%%%%
\subsection{Change in the mirrored-loop displacement}
%%%%%%%%%%

\begin{figure}[htbp]
\centering\includegraphics[width=.69\linewidth]{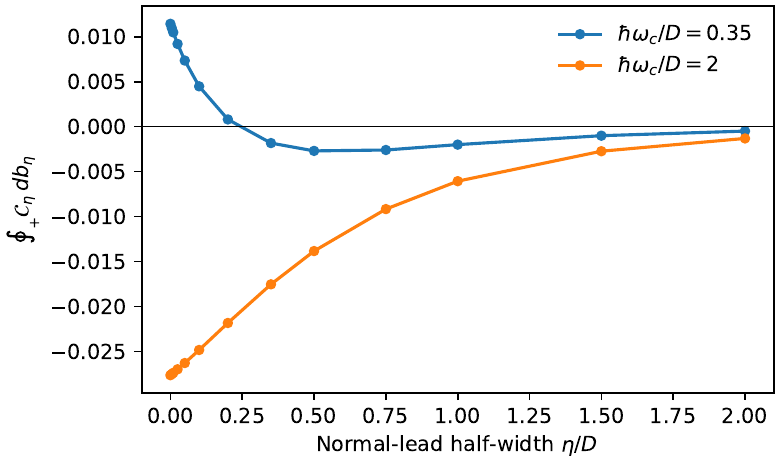}
\caption{Second-order reflected-loop coefficient versus the
single-particle energy half-width supplied by the normal lead.
Both curves use the same lead and the same loop. Symbols show the
integrals for the indicated mechanical bandwidths; lines connect
calculated points. The zero-width points use the analytic discrete
spectrum.}
\label{fig:finite_normal}
\end{figure}

Take counterclockwise circles $(\epsilon_0,\Delta_d)=
(\pm D/2+(D/2)\cos\varphi,D+(D/2)\sin\varphi)$
and $k_{\rm B}T=D/2$. At $r=\gamma_{20}/(\gamma_{10}+\gamma_{20})=1/4$,
the scalar $n_\eta^2$ term in the connection vanishes. The normal
lead preserves gate reflection: $b_\eta$ and $\mathcal C_\eta$ are
even in $\epsilon_0$, and $n_\eta-1$ is odd. The common first-order
displacement therefore cancels in the half-difference $H$ between the
positive- and negative-center loops. For $x=-a b_\eta$, site slope
$\ell$ and weak drag modulation $\nu$, the result is
\begin{equation}
 H= a\ell r(1-r)\nu^2 I_\eta+O(\nu^3),\qquad
 I_\eta=\oint_{+D/2}\mathcal C_\eta\,db_\eta .
\end{equation}
Figure~\ref{fig:finite_normal} and the values below refer to this
signed coefficient. The overall sign of $H$ also involves $a\ell$.

%%%%%%%%%
\begin{center}
\begin{tabular}{r|rr}
$\eta/D$ & $I_\eta$ at $E_c/D=0.35$ & $I_\eta$ at $E_c/D=2$\\\hline
$0^+$ & $+0.011430$ & $-0.027627$\\
0.05 & $+0.007348$ & $-0.026277$\\
0.10 & $+0.004478$ & $-0.024826$\\
0.20 & $+0.000805$ & $-0.021822$\\
0.35 & $-0.001827$ & $-0.017527$\\
0.50 & $-0.002694$ & $-0.013830$\\
1.00 & $-0.001997$ & $-0.006060$
\end{tabular}
\end{center}

%%%%%%%

%%%%%%%

At $\eta/D=0.10$ the small-bandwidth signal retains about 39\%
of its narrow-line magnitude, whereas the larger-bandwidth signal
retains about 90\%. The small-bandwidth coefficient crosses zero
at $\eta/D\simeq0.233$ and is negative at the subsequent sampled
widths through $2D$. The larger-bandwidth coefficient stays negative
throughout the scan. Thus changing the mechanical bandwidth reverses
the displacement half-difference over a finite weak-hybridization
range. Stronger hybridization removes this sign contrast for the two
bandwidths tested. The threshold depends on the thermalizer, temperature
and stroke. It includes the change in the equilibrium shape response
as well as the broadening of the noise.

For numerical integration we use $E=sR+\eta\tan u$, which converts
$L_s(E)dE$ to $du/\pi$ on $(-\pi/2,\pi/2)$, and apply composite
Gauss--Legendre quadrature to both energies. We sample 96 equally
spaced stroke phases and differentiate $b_\eta(\varphi)$ by periodic
Fourier differentiation. Refining the energy quadrature and the
angular mesh reproduces the sign contrast near the crossing.
The accompanying script specifies all nodes and computes the zero
by bracketing the small-bandwidth coefficient between $0.20D$ and
$0.35D$.

%%%%%%%%%%%%%%%%%%%%

\end{document}